\documentclass[a4paper,11pt,twocolumn]{extarticle}

\newcommand{\RunningTitle}{Verifiable handoff of settled research agreements}

\usepackage[utf8]{inputenc}
\usepackage[T1]{fontenc}
\usepackage[english]{babel}
\usepackage{amsmath,amssymb}
\usepackage{XCharter}
\usepackage[xcharter,bigdelims,vvarbb]{newtxmath}
\usepackage{microtype}
\usepackage[left=2.2cm,right=2.2cm,top=3cm,bottom=3cm,headheight=40pt,headsep=20pt,a4paper]{geometry}
\usepackage{xcolor,graphicx,booktabs,tabularx,array,longtable}
\usepackage{caption}
\usepackage{fvextra}
\usepackage{fancyhdr,changepage}
\usepackage[explicit]{titlesec}
\usepackage{tikz}
\usetikzlibrary{arrows.meta,positioning}
\usepackage{xurl}
\usepackage[authoryear,sort&compress,round]{natbib}
\usepackage[colorlinks=true,allcolors=blue]{hyperref}

\newcommand{\footerfont}{\color{black}\normalfont\fontsize{8}{10}\selectfont}
\let\DefaultHeadRule\headrule
\let\DefaultFootRule\footrule
\renewcommand{\headrule}{\color{gray}\DefaultHeadRule}
\renewcommand{\footrule}{\textcolor{gray}{\DefaultFootRule}}
\fancypagestyle{firststyle}{%
  \fancyhf{}%
  \fancyfoot[R]{\footerfont \thepage}%
}

\newcommand{\headingfont}{\color{black}\bfseries\fontsize{13}{14}\selectfont}
\titleformat{\section}{\large\bfseries\headingfont}{\thesection.}{0.5em}{#1}[]
\titleformat{name=\section,numberless}{\large\bfseries\headingfont}{}{0em}{#1}[]
\titleformat{\subsection}{\bfseries}{\thesubsection.}{0.5em}{#1}[]
\titleformat{\subsubsection}{\bfseries\itshape}{\thesubsubsection.}{0.5em}{#1}[]
\titlespacing*{\section}{0pc}{3ex plus4pt minus3pt}{5pt}
\titlespacing*{\subsection}{0pc}{2.5ex plus3pt minus2pt}{2pt}
\titlespacing*{\subsubsection}{0pc}{2ex plus2.5pt minus1.5pt}{2pt}

\DeclareCaptionLabelSeparator{pipe}{ $\vert$ }
\newcommand{\titlefont}{\color{black}\normalfont\bfseries\fontsize{21}{23}\selectfont}
\newcommand{\absfont}{\bfseries\linespread{1.2}\fontsize{10}{12}\selectfont}
\newcommand{\keywordsfont}{\itshape\linespread{1.2}\fontsize{11}{12}\selectfont}
\newcommand{\paperkeywords}{}
\makeatletter
\renewcommand{\maketitle}{%
  {\titlefont\hyphenpenalty=10000\leftskip=.105\linewidth\rightskip=.105\linewidth
   \parfillskip=0pt\noindent\@title\par}%
  \vskip11pt
  {\centering\@author\par}%
  \vskip20pt
}
\renewenvironment{abstract}
  {\noindent\begin{minipage}{\linewidth}\absfont\ignorespaces}
  {\unskip\end{minipage}}
\makeatother

\AtBeginDocument{\raggedbottom}
\newcolumntype{Y}{>{\raggedright\arraybackslash}X}
\newcolumntype{P}[1]{>{\raggedright\arraybackslash}p{#1}}
\newcommand{\doi}[1]{URL \url{https://doi.org/#1}}

\title{Verifiable handoff of settled research agreements across institutional and Ethereum Virtual Machine services}

\date{}
\author{Lukas Weidener\textsuperscript{1}, Kevin Noessler\textsuperscript{1} and Phillip Lee\textsuperscript{1}\\
  \textsuperscript{1}Molecule AG, Neuhausen am Rheinfall, Switzerland}

\renewcommand{\paperkeywords}{research funding, provenance, interoperability, Ethereum, research objects, reproducibility}

\makeatletter
\hypersetup{pdftitle={\@title},pdfauthor={Lukas Weidener, Kevin Noessler and Phillip Lee}}
\makeatother

\begin{document}
\twocolumn[{%
  \maketitle
  \begin{abstract}
When a research funding service shuts down, how can the next sponsor verify what work was agreed, whether it was completed and who was paid? We tested whether the Scientific Funding and Verification Protocol (SFVP) could preserve that evidence. Our simulated agreement paid for comparing two ways to predict Ad\'{e}lie penguin body mass from public measurements, even if the comparison was inconclusive. The paying service saved the signed records before shutdown. After shutdown, our test software assembled the evidence package, signed a checkpoint and saved a copy of the checkpoint in a separate trust file. We tested transfers between two SQLite databases and in both directions between SQLite and a local Ethereum Virtual Machine. We verified all nine original payments without querying the source. In six of the nine prespecified cases the receiving parties funded a follow-up, including three cases in which the source recommended stopping. Each follow-up required fresh signatures and synthetic funds and settled once. Two verification programs agreed on the tested packages after we clarified how to sort filenames. Both rejected all 1,897 applicable invalid inputs in a schedule of 2,200 cases. None of ten interruption tests produced a duplicate payment, although a lost response could leave the event history incomplete. In a separate test, a token-bound smart account (Onchain Labs) requested a follow-up. We also tested that account and a reference account as executors. For both, a former owner's earlier approval remained invalid even after that owner regained control. Fresh approval led to one payment per case. Verifying a past payment gave the receiver no authority to spend new funds.
  \end{abstract}
  \vskip1em \noindent{\keywordsfont Keywords: \paperkeywords}
  \vskip20pt
}]
\thispagestyle{firststyle}

\section{Introduction}

What does a sponsor need to know before funding the next stage of a study? Code and data can show how researchers obtained a result. They may leave open what the funders agreed to pay for, who confirmed that the work was complete and whether the fee was paid. Once the service that administered the agreement shuts down, the next sponsor needs a record that answers those questions without consulting that service.

University research agreements can specify the work, each party's financial contribution and rights to use the results \citep{lambertToolkit}. A funder can agree to pay for completing a procedure even when its outcome is inconclusive. Reproducing the analysis requires the inputs, methods and execution environment \citep{pengReproducible,sandveRules,stoddenReproducibility}. Verifying the payment also requires evidence that the work the assessor accepted was the work the parties commissioned.

The handoff profile for the Scientific Funding and Verification Protocol (SFVP) links the signed terms, the evidence of completed work, the assessor's decision and the payment receipt. Those records concern an agreement the original parties have already fulfilled. A follow-up calls for a new decision about who will do the work and who will pay for it. Can a receiving service verify the earlier settlement after the paying service shuts down and still require fresh consent and funds before it commissions a follow-up?

\section{Related work}

Research Object Crate (RO-Crate) packages research materials with a description of their context. The PROV Ontology (PROV-O) can describe how a person, a dataset and an activity that used the data relate to one another \citep{roCrate,provO}. The Common Provenance Model lets different organizations describe where a record came from and how it changed \citep{commonProvenance}. \citet{cwlProv} demonstrated interoperable packaging of Common Workflow Language runs using the PROV provenance model and research objects. \citet{workflowRunPaper} extended this approach across workflow systems with three levels of detail. A Process Run Crate describes tool executions. A Workflow Run Crate identifies a workflow execution and its inputs and outputs. A Provenance Run Crate adds internal details such as step executions and intermediate results. The Workflow Run Crate specification defines which descriptions a package must include \citep{workflowRunCrate}. Five Safes RO-Crate also records approval and assessment of workflow requests in a trusted research environment \citep{fiveSafes}. Its approval concerns permission to run a workflow under a data-access policy. Before funding a follow-up, the receiver also needs to establish whether the procedure was the one accepted by the parties, whether an authorized assessor approved completion, and whether the source settled the fee.

The Decentralized Virtual Research Environment (D-VRE) of \citet{dvre} integrates collaborative notebooks with research agreements and asset management on Ethereum, while \citet{informationEcosystem} examine how a distributed ledger can enforce selected rules in an ecosystem that continues to rely on conventional information services. \citet{verifiableBadging} describe verifiable badges for scientific-review credentials, and \citet{autonomousSoftwareOrg} connect software governance and funding decisions to execution histories on the Bloxberg network. These systems show how agreements, assessments or governance actions can be recorded while the administering infrastructure is available. Table~1 compares those functions with the checks needed after the administering service stops.

In TABS, \citet[Section~5.3.3]{tabs} use diagrams written in Business Process Model and Notation (BPMN) to coordinate work through smart contracts and include attestations of execution on a separate chain. In RESTChain, \citet[p.~4 and Section~4.2.4]{restChain} describe how the contract enforces message order and checks who sent a request. Participants can audit the returned data when a service produces an unexpected result. \citet{contractRepair} study repair of incomplete contractual workflows after unexpected events. A receiving service in our study starts from an agreement that has already settled. It checks that settlement and obtains new authority for a distinct task.

\citet[Section~4.1]{blockchainAsPartner} distinguish productive roles in a supply chain from the contractual allocation of costs and returns, a distinction that is particularly pertinent when reproducible research work earns payment regardless of the direction of its findings.

\begin{table*}[tp]
\centering\footnotesize
\caption*{Table 1 $\vert$ Functions in prior work and the corresponding handoff question.}
\begin{tabularx}{\textwidth}{@{}P{0.22\textwidth}P{0.3\textwidth}Y@{}}
\toprule
\textbf{\textbf{Prior capability}} & \textbf{\textbf{Representative work}} & \textbf{\textbf{Additional question in this study}} \\
\midrule
Portable research descriptions and provenance & PROV-O, RO-Crate, Common Provenance Model, Workflow Run RO-Crate \citep{roCrate,provO,commonProvenance,workflowRunPaper} & Do the evidence, original assent and settled payment identify the same completed obligation? \\
Agreement-governed research asset sharing & D-VRE \citep{dvre} & How is an already settled agreement bound to new consent and destination reserves? \\
Research credentials and execution history & Verifiable Badging; AutonomousSoftwareOrg \citep{verifiableBadging,autonomousSoftwareOrg} & Can a destination verify the completed obligation without consulting its source and then obtain fresh funding authority? \\
Cross-component coordination and workflow repair & TABS, RESTChain, upgrade-and-repair mechanisms \citep{tabs,restChain,contractRepair} & Can completed work remain unchanged while a separately funded successor is admitted? \\
Productive and economic roles in supply chains & Blockchain-as-a-Service / Blockchain-as-a-Partner \citep{blockchainAsPartner} & Are the configured financial obligations consistent and conserved across the transition? \\
\bottomrule
\end{tabularx}
\end{table*}

A typed signature identifies the account that signed a message and covers both the message fields and the service or contract for which they were signed. The World Wide Web Consortium's credential model also distinguishes credential verification from a relying party's decision to trust the claim \citep{eip712,vcDataModel}. In SFVP, the receiver verifies the original signatures under the roles in effect when the agreement was accepted. The receiving ledger checks current authority before it commits funds to a follow-up.

\section{Model and implementation}

\subsection{Terms, roles and the handoff}

In SFVP, a \emph{research obligation} is the recorded agreement on a procedure, the evidence to be delivered, the assessment and the payment. A completed, assessed and settled task can serve as the \emph{parent} of a new agreement (Supplement S1). Legal enforceability is outside the scope of the protocol.

\begin{table}[tb]
\centering\footnotesize
\caption*{Table 2 $\vert$ Terms in the SFVP handoff profile. See Supplement S1.}
\renewcommand{\arraystretch}{1.09}
\begin{tabularx}{\columnwidth}{@{}P{0.33\columnwidth}Y@{}}
\toprule
\textbf{Term} & \textbf{Meaning} \\
\midrule
\textbf{Stage or task} & One contracted unit of work, from acceptance through assessment and settlement. \\
\textbf{Parent} & The completed, assessed and settled task referenced by a follow-up. \\
\textbf{Successor or child} & A distinct task authorized and funded at the destination. \\
\textbf{Lineage} & The parent reference, successor agreement and records connecting them. \\
\textbf{Stop decision} & A decision not to create a successor; the parent's payment is unchanged. \\
\textbf{Funder / executor / assessor} & The parties providing funds, performing work and issuing its assessment, respectively. \\
\textbf{Controller} & The party permitted to authorize current project operations; it need not be the payment recipient. \\
\addlinespace[2pt]
\textbf{Authority epoch} & An increasing version number used to invalidate credentials issued before a control change. \\
\textbf{Checkpoint} & A trusted reference to a source history or block, supplied separately from the incoming package. \\
\addlinespace[2pt]
\textbf{Importer} & The destination-approved party that attests that parent verification succeeded. \\
\textbf{Producer / verifier} & Software that constructs a package / checks whether the package satisfies the profile. \\
\textbf{Signed core / descriptive wrapper} & The committed agreement and evidence / a separate container for permitted non-authoritative annotations. \\
\bottomrule
\end{tabularx}
\end{table}

The signed terms identify who will do the work, who will receive the fee, how the funders will divide it, which protocol applies and whether a bond is required. The assessor records whether the executor followed the procedure and what result it produced. The agreement pays the accepted fee when the recorded assessment confirms completion of the agreed procedure, even when the scientific label is inconclusive. While the assessment is pending, the fee remains reserved.

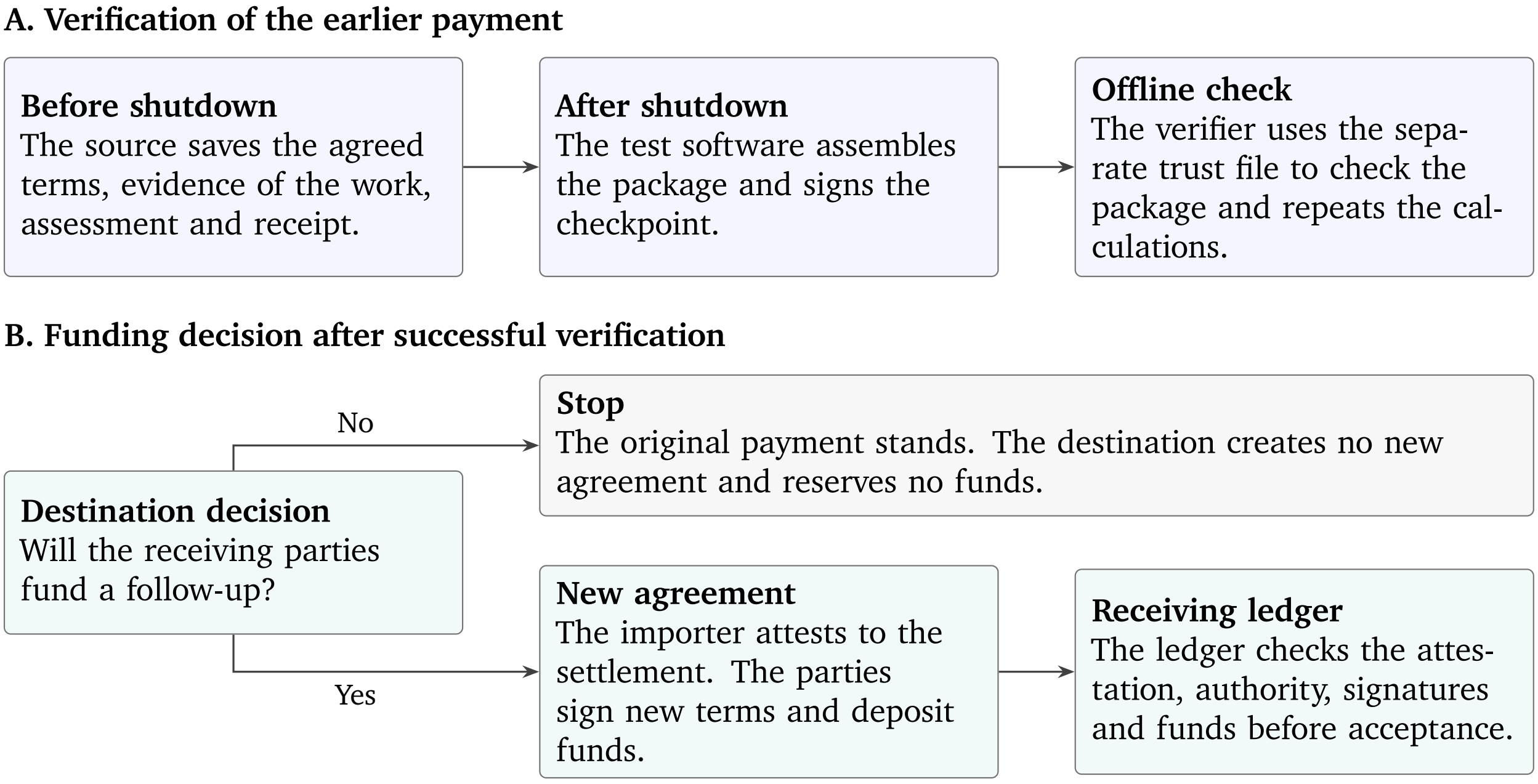
\begin{figure*}[tp]
\centering
\begin{tikzpicture}[
  font=\small,
  heading/.style={anchor=west,inner sep=0pt,font=\small\bfseries},
  panel/.style={anchor=west,draw=black!55,rounded corners=2pt,align=left,
                text width=4.57cm,minimum height=2.35cm,inner sep=5pt},
  link/.style={semithick,draw=black!75,-{Stealth[length=1.8mm]}}]
  \node[heading] at (0,0) {A. Verification of the earlier payment};
  \node[panel,fill=blue!4] (source) at (0,-1.56)
    {\textbf{Before shutdown}\\The source saves the agreed terms, evidence of the work, assessment and receipt.};
  \node[panel,fill=blue!4] (pack) at (5.75,-1.56)
    {\textbf{After shutdown}\\The test software assembles the package and signs the checkpoint.};
  \node[panel,fill=blue!4] (verify) at (11.5,-1.56)
    {\textbf{Offline check}\\The verifier uses the separate trust file to check the package and repeats the calculations.};
  \draw[link] (source.east) -- (pack.west);
  \draw[link] (pack.east) -- (verify.west);
  \node[heading] at (0,-3.39) {B. Funding decision after successful verification};
  \node[panel,minimum height=1.75cm,fill=teal!5] (choice) at (0,-5.70)
    {\textbf{Destination decision}\\Will the receiving parties fund a follow-up?};
  \node[panel,text width=10.32cm,minimum height=1.45cm,fill=black!3] (stop) at (5.75,-4.55)
    {\textbf{Stop}\\The original payment stands. The destination creates no new agreement and reserves no funds.};
  \node[panel,minimum height=2.2cm,fill=teal!5] (admit) at (5.75,-6.98)
    {\textbf{New agreement}\\The importer attests to the settlement. The parties sign new terms and deposit funds.};
  \node[panel,minimum height=2.2cm,fill=teal!5] (dest) at (11.5,-6.98)
    {\textbf{Receiving ledger}\\The ledger checks the attestation, authority, signatures and funds before acceptance.};
  \draw[link] (choice.north) |- node[pos=.70,above,font=\footnotesize] {No} (stop.west);
  \draw[link] (choice.south) |- node[pos=.70,below,font=\footnotesize] {Yes} (admit.west);
  \draw[link] (admit.east) -- (dest.west);
\end{tikzpicture}
\caption{Verification and funding in the nine handoff tests. The same test software assembled the package and wrote a copy of the checkpoint to a separate trust file after shutdown. The verifier checked the package before the destination started. Only a funded follow-up required an importer's attestation, fresh signatures and new deposits.}
\label{fig:handoff-1}
\end{figure*}

The source records the terms, assessment and payment before it shuts down (Figure~\ref{fig:handoff-1}). A verifier checks the evidence against a checkpoint supplied separately from the package. The source can recommend whether to continue. The receiving parties decide whether to sign and fund a new agreement. Their decision leaves the original payment and the terms of the completed task unchanged.

For each funder, deposits equal available funds plus reserved shares, paid shares and amounts returned to that funder. Cancellation releases a reservation back into the available balance. Returning fee capital to the original funder removes it from the programme's spendable funds; the amount is counted as returned, not also as available. Executor collateral is accounted for separately (Supplement S1.4). A successor uses destination deposits and has its own participants and accepted terms. It need not reuse the parent's funders or their identities.

Each parent package contains twelve files. The manifest (\texttt{parent.json}) describes the agreement and lists ten evidence files. The twelfth file (\texttt{seal.json}) contains the inventory of those eleven files and the signed checkpoint that binds them (Supplement S1.2). When the destination accepts an import, it marks the SHA-256 hash of the canonical manifest (\texttt{parentDigest}) as used. A second import of the same digest is refused even with a new successor stage identifier. Cancelling the follow-up does not allow the same destination to use that manifest again. Each import decision also has a single-use number, or nonce. If acceptance fails, the destination reverses the reservations and leaves both the nonce and the manifest available for a valid request. The evaluation fixed the source and checkpoint. It did not establish uniqueness across differently committed exports of the same source stage or across later accepted checkpoints. A stop decision creates no child and consumes no import key.

\subsection{Who signed the earlier agreement and who can approve the next one?}

Historical assent denotes recorded acceptance of an earlier agreement; fresh consent denotes authorization of the new agreement. Signature validity answers who signed a message. Authorization additionally asks which role, task and time that message concerns. An executor's valid signature on an old agreement remains evidence that the agreement was accepted even after project control changes. It does not authorize the signer to create a new agreement or spend current reserves.

Suppose A controls an executor account, transfers control to B, and later regains it. The account address and the person in control are now the same as at the start. A receiver still needs to distinguish an approval that A issued during the first period from one that A issued after returning. In the base profile, the programme epoch records a change in programme authority. For a transferable executor, the account can change hands while that epoch stays fixed. The extension in Section 4.5 therefore binds each new executor approval to a version that advances with each transfer of account control.

The contributing funders, the executor and the controller sign the new agreement. The assessor signs later, after reviewing the completed work. Import attestations and service-history signatures serve separate roles. Section 5.1 reports the acceptance-signature audit.

\subsection{What the verifier checks and what the receiving ledger enforces}

For a parent agreement, the verifier returns \textbf{verified}, \textbf{pending source proof}, or \textbf{rejected}. Missing source proof or a nonfinal source assessment is pending; malformed or contradictory evidence, bad signatures and unsupported profiles are rejected. A missing mandatory trust file can instead stop setup before a verifier runs. A verified parent is eligible for consideration. The source recommendation cannot authorize or prohibit new spending. Table 3 identifies which checks the off-chain verifier performs and which the receiving ledger enforces.

\begin{table*}[tp]
\centering\footnotesize
\caption*{Table 3 $\vert$ Admission conditions, responsible components and failure decisions. The full verifier runs off chain. The importer attests parent eligibility; the native gate independently enforces the new agreement's local conditions.}
\begin{tabularx}{\textwidth}{@{}P{0.19\textwidth}P{0.18\textwidth}P{0.3\textwidth}Y@{}}
\toprule
\textbf{\textbf{Condition}} & \textbf{\textbf{Checking component}} & \textbf{\textbf{Evidence / state}} & \textbf{\textbf{Failure decision}} \\
\midrule
Completed, compliant and settled parent & Full verifier & Historical assent, procedure, result, assessment, accounting; required status 4 and settlement count 1 & Missing/nonfinal proof: pending; contradiction: rejected \\
Accepted source and checkpoint & Full verifier using external policy & Source domain/operator/code, exact checkpoint, permitted roles, data and plan identities & Missing proof: pending; mismatch: rejected \\
Binding the parent to this successor & Full verifier, then importer and native gate & Parent, checkpoint, evidence/policy and full child-terms digests; destination domain & Incorrect binding or unauthorized signature: refusal \\
Fresh participant consent and current authority & Native gate; also checked in lineage verification & Ordered funder/executor/controller signatures, current epoch, expiry, nonces and distinct child identity & Invalid or stale authority: refusal \\
New funds and no repeated local import & Native gate; also checked in lineage verification & Available fee/bond reserves and unconsumed parent digest & Insufficient funds or replay: refusal with rollback \\
\bottomrule
\end{tabularx}
\end{table*}

The verifier reads a trust file supplied separately from the evidence package. The file identifies the accepted source instance, source domain and operator, software identity, permitted historical roles, data and plan hashes, proof mode and exact checkpoint. In the institutional proof mode (T0), the verifier checks a history signed by the operator. In the local Ethereum Virtual Machine (EVM) proof mode (T1), it checks transactions, receipts and code against a block reference accepted in advance. The EVM checkpoint binds the file inventory and source digests, parent stage, settlement transaction, block number and hash, and code hash. This check uses the specified local block. It does not independently prove that a public network included the receipt or finalized the block. Supplement S1 specifies the checkpoint fields and the different T0/T1 interpretation.

The destination fixes an importer key and trust-policy hash before it can accept an attestation. An \nolinkurl{ImportDecision} binds the parent to the child terms, destination programme/stage, checkpoint, evidence/policy hashes, current epoch, proof tier, expiry and nonce. The native gate requires that signature together with fresh participant signatures and local reserves. A dishonest approved importer can falsely attest parent eligibility and pass the importer-signature check. It cannot, through that signature alone, forge the required participant signatures, provide absent reserves or rewrite the source's settled record. If all other conditions are met, however, the destination may fund a successor whose purported parent was ineligible. This is an explicit trust failure, not an attack prevented by the profile.

Operational accountability requires the destination to preserve the accepted trust policy, importer identity, attestation and verification record. Selection of an accountable checkpoint supplier, key-management procedures and any multi-verifier approval policy is a deployment responsibility; the experiment does not evaluate automatic key rotation, quorum approval or revocation services. Verifier B is used to evaluate interoperability and does not add a second required signer to the tested gate.

A destination records which parent manifests it has already accepted. Two disconnected destinations can therefore fund separate successors from the same settled task. Each uses its own funds, but the pair can violate a sponsor's rule permitting only one successor. Enforcing that rule across destinations requires shared coordination and a funding policy that recognizes it. Supplement S1 identifies the corresponding trust assumptions.

\subsection{How the services record payments and annotations}

The institutional service commits its balance change and signed receipt together in a SQLite immediate transaction with full synchronous writes. The EVM implementation executes Solidity contracts on a local node using synthetic assets. The contract was compiled with Solidity 0.8.30, 200 optimizer runs, compilation through the intermediate representation (viaIR), and the Cancun EVM target; the configured chain identifier is 31337. The node is Anvil 1.8.6, identified from the retained binary hash. Supplement S4 records the software-identity evidence and distinguishes the original launch from later state-restoration commands.

Both services enforce the same accepted beneficiaries, contribution accounting, authority and settlement rules. The SQLite service also checks signatures and saves payments and receipts so they can be recovered after a restart. The test agreement specifies a fee of 1,053,685 local units and no bond. Supplement S3 shows how we checked the agreed fee against the funding conditions. Estimating an optimal grant size would require a different calculation.

The signed records link the workflow, input data, assessment policy, scientific output and financial terms. Together they form the evidence core. A descriptive wrapper can add a sourced display name or encoding while referencing the unchanged core. It cannot override payment, authority, workflow, scientific outcome, source proof or reuse rights. A verifier checks the signed record before it interprets permitted annotations. The annotator has no authority over the settled agreement.

\section{Evaluation methods}

\subsection{Testing continuation after source shutdown}

We used synthetic balances on three routes. We transferred records between two institutional services and in both directions between an institutional service and a local EVM. For each route, we specified the source recommendation and the destination decision in advance. The receiving parties funded a follow-up in two cases per route and stopped in the third (Table S6).

In each case, the source paid for the first analysis and saved the signed records. Once the source worker and any local node had exited, the test software assembled the package, signed the checkpoint with the source operator's test key and wrote a copy of that checkpoint to a separate trust file. The same project controlled both inputs. A verifier checked the package against the trust file before the destination started.

Each funded destination received new deposits, checked the package again and obtained fresh signatures before accepting the follow-up. We checked the shutdown and startup times and counted the destination's queries to the source.

On each route, the first funder supplied three fifths of the fee in one continuation and two fifths in the other. The second funder supplied the remainder. The two fee splits and the two types of record (source or follow-up) defined four comparison groups. Within each group, we compared each of the other two routes with an anchor route, giving eight comparisons in total. The anchor was SQLite-to-EVM for the three-fifths split and EVM-to-SQLite for the two-fifths split. We compared terms, balances, the executor's bond, authority epoch and scientific outcome. Recipient addresses were compared by role because each destination used new test identities. Supplement S1.6 identifies the routes and comparison records.

\subsection{A fixed prediction task and its payment conditions}

Two funders agreed to pay an executor to compare two ways to predict body mass. We chose the public Palmer Penguins dataset because it records each bird's flipper length and measured mass, so another service could check the predictions against the same observations \citep{palmerPenguins,palmerStudy}. We used the 49 eligible Ad\'{e}lie records from 2007 to fit a straight line by ordinary least squares, with body mass as the outcome, flipper length as the predictor and a fitted intercept. This gave one estimate for each flipper length. Our comparison method gave every bird the same estimate, the mean mass of those 49 birds. We kept both prediction rules fixed and compared their estimates with measured masses for 50 birds in 2008 (the original task) and 52 in 2009 (the follow-up).

The first eligible bird in the 2008 data had a 186~mm flipper and weighed 3,500~g. To the nearest gram, the two predictions were 3,696~g from the 2007 average and 3,678~g from flipper length. Using flipper length reduced the absolute prediction error from 196~g to 178~g, a reduction of 18~g. The agreed test asked whether the median reduction in absolute error exceeded 100~g. For each year, we used unrounded predictions to count how often the reduction exceeded 100~g and how often it fell below 100~g. We used an exact paired sign test with a probability threshold of 0.025 in each tail. We recorded `supported' if the test indicated a median reduction in error above 100~g, `not supported' if it indicated a reduction below 100~g, and `inconclusive' if neither condition was met. The analysis plan preceded inspection of the comma-separated values (CSV) file, although illustrative metadata had already been available. Exact formulas, fitting coefficients, prediction checks and both outcome calculations appear together in Supplement S3.

The audit checked the signed fee, bond and funder shares. For each stage it recovered the signatures of both funders, the executor and the controller, and checked each signer against their recorded role. The parties fixed the criterion and fee before the analysis. Another task would require a new agreement on the scientific criterion, assessment procedure and fee.

\subsection{Comparing implementations and testing invalid inputs}

Two package producers constructed eight supported packages from local records. The second used separate project-specific code to encode and validate the files. Two separately implemented verifiers checked these packages and 18 original exports, including stop records. We checked the two verifiers' admission decisions and compared the six fields both report about the earlier agreement, its evidence and its source: \texttt{parentDigest}, \nolinkurl{checkpointDigest}, \nolinkurl{parentEvidenceHash}, \nolinkurl{parentPolicyHash}, \texttt{proofTier} and \texttt{sourceKind} (Supplement S1). Verifier B also returns a fuller authoritative record, which is checked against frozen expectations derived from source records. We also checked verifier A's six fields against the values expected from the source records. Only the six fields yielded by both verifiers enter the cross-implementation comparison.

The second verifier has separate project-specific parsing, typed-message declarations, signature checks, event reconstruction, per-party accounting and exact calculation logic. The two programs share standard libraries for JavaScript Object Notation (JSON), cryptography and the application binary interface (ABI) used to encode contract calls. Both verifiers were developed within the same project, and the developers had seen prior code.

The 28 fixed challenge cases test 15 groups of requirements, called predicate groups in the specification. Each case has an expected decision justified by the relevant rule. For each invalid case, we recorded the first check that rejected it. For example, if the verifier detected an altered file before it read the payment amount, that case tested file integrity and gave no evidence about the payment rule. Valid controls check that the programs continue to accept legitimate input.

We report 45 constructed adverse cases, 30 EVM tests and 29 institutional tests separately because the suites share cases and checks. Both ledger suites tested payment under all three scientific outcome labels, the use of nonzero bonds and the allocation of funds after a final sanction. A separate institutional test deliberately omitted the check that a signer held the required role and recorded whether forged consent was then accepted.

For the generated-input evaluation, we fixed the two verifier versions, input packages, trusted references, modification rules, random seeds and expected outcomes. The schedule comprised 1,000 changes to committed file bytes, 1,000 changes to structured fields and 200 changes to archive transport. It drew on eight producer packages, 18 original exports and one descriptive wrapper. Structured changes targeted, for example, a role, amount, signature, file path or reference to an earlier agreement. The transport controls changed only file order or compression inside a ZIP archive and preserved every extracted byte. Original participant signatures, checkpoints and external trust references were not replaced. Inapplicable combinations were recorded rather than replaced. Each expected decision was derived from the profile and retained records; the first check that rejected an input determined what could be inferred from the refusal.

\subsection{Interruption tests, metadata checks and execution costs}

To determine whether a lost response could cause a second payment, each service was interrupted at five points: before successor acceptance committed, after acceptance but before its response was received, before settlement committed, after payment but before acknowledgement, and at restart with a subsequent retry. The institutional tests terminated the process at specified transaction boundaries and reopened its SQLite database. The EVM tests distinguished transactions waiting for inclusion from those already included. They stopped the Anvil node and restored its recorded state using the \nolinkurl{--state} option. Each case began with a settled parent and used 150 newly supplied synthetic child units, fresh consent and an importer's attestation. Persisted balances and transaction receipts were checked separately from the adapter's in-memory event log.

The metadata evaluation applied version 0.13.0 of the RO-Crate validator \citep{rocValidator}. Mandatory and recommended checks, skipped checks, local checks of workflow records and contractual admission were reported separately because they answer different questions. For EVM operations, transaction receipts provided the gas consumed: a measure of computational work charged by the ledger. We did not measure comparable operating costs or elapsed times across the two services.

On a fresh copy of the software on macOS ARM64, we checked the saved records and recalculated the reported values without starting the original service. A separate mode reran the generated-input schedule. Separate engineering tests cover Python functions, recompilation of the contract, Solidity code and communication between a client and a local EVM node. These tests do not regenerate the original shutdown and recovery experiments. Supplement S4 gives the execution environments and the checks completed in each. The separate account integration experiments ran on Linux. The implementations and the expected outcomes were prepared under shared project governance and with shared assistance (see the generative AI declaration).

\subsection{Account decisions and executor consent}

In the dispatch experiment, an Onchain Labs account on a local EVM supplied a decision to a receiving SQLite ledger. In a token-bound account, ownership of a specified token determines who controls the account \citep{erc6551}. In the Onchain Labs system deployed on Base, the owner of a non-fungible token (NFT) called the LabNFT controls the corresponding Lab smart account. The system also provides onchain roles for people and AI agents and a registered link to the project's offchain data room \citep{leeOnchainLabsPaper}. We compared two fresh SQLite destinations using one settled source agreement. Both destinations enforced the same acceptance and settlement rules. The source settled its task, exported the signed records and stopped. Two verifiers checked the package assembled from those records against a separately supplied checkpoint. In the direct comparison the destination used its existing admission process. The second destination used the same terms, participant roles and reserves, and waited for an account decision before dispatch.

The pinned Onchain Labs factory created the project account in the local Foundry EVM. The owner called a decision recorder through the account. The call linked the decision to the verified prior agreement, the checkpoint, a file version and digest, the destination domain, the proposed follow-up terms and a single-use nonce. The file version and digest were synthetic values standing in for a file in the Lab's data room, which this experiment did not exercise. The adapter checked the recorder address, project account, decision, nonce and the digest of those fields before dispatch. The receiving ledger then applied its existing checks for an approved importer's attestation, fresh consent and destination reserves. Supplement S4.5 identifies the account code and retained receipts.

In a second experiment, we named the account as the executor and fee recipient. Here the executor is the party that performs the work under the SFVP terms, which is distinct from an executor module in Onchain Labs. We paired the Lab account from the pinned Onchain Labs source with a test copy of the LabNFT that counts transfers. For comparison, we implemented a minimal control account that increments its own counter when control changes. Both expose the same two inputs to the receiver: the authority version and the account's response when asked whether a signature is valid under the Ethereum contract signature standard ERC-1271 \citep{erc1271}. The approval binds the chain, receiving ledger, executor address, agreement action and authority version. On the SFVP derivative the funder and programme controller also sign the new terms.

We tested each account on two local EVM ledgers. A simplified ledger checked executor approval and paid the fee. A derivative of the SFVP contract also required an importer's attestation, signed evidence submission and a signed assessment. In each case the source process settled a parent and exited. A trusted observer recorded the export digest. A fresh destination process used that digest and recreated the account configuration in a separate simulated EVM state. Supplement S4.6 gives the transfer sequence, checks and reproduction procedure.

\section{Results}

\subsection{Completed obligations and separately funded successors}

In six of the nine prespecified cases, the source recommended stopping. The receiving parties stopped in three cases and funded a follow-up in the other three, one on each route. Those three follow-ups carried the label \emph{Replicate}. In the remaining three cases the source recommended replication and the destination chose \emph{Redirect} (Table S6). Both labels led to the same analysis of the 2009 observations with the fixed 2007 model and the 100~g threshold.

All nine source agreements and all six follow-ups settled once. No destination queried the source after shutdown. Both fee splits produced a settled follow-up on each route. For each task and fee split, we compared two routes with a reference route. The selected fields, including authority epochs, fee shares and amounts paid, matched in all eight comparisons (Table S7).

Compared with assigning every bird the 2007 average mass, using flipper length brought the prediction more than 100~g closer to the measured mass for 18 of 50 birds in 2008 and 19 of 52 in 2009. In neither year did the sign test establish that the median reduction in error was above or below 100~g (Table S12). The ledger released the fee because the assessor confirmed completion of the agreed procedure. The audit matched 15 economic records to their signed commitments and verified 60 acceptance signatures (two funders, an executor and a controller per agreement). The two shares of 632,211 and 421,474 summed to the agreed 1,053,685 synthetic units. The nine source payments covered the 2008 evaluation and the six follow-up payments covered the 2009 evaluation.

\subsection{Separate implementations expose an ordering ambiguity}

One verifier accepted a descriptive wrapper that the other rejected. The phrase ``sorted full core inventory'' allowed two interpretations: ordering whole path strings or ordering their path components.

Whole-string sorting places \nolinkurl{parent-trust.json} before \nolinkurl{parent/assessment.json}. Comparing tuples of path components puts the nested file first (Figure 2). The wrapper profile adopted path-component order. The order of the inventory entries changed, while the files and their contents stayed the same. After clarification, both verifiers agreed on the decisions and shared fields for all eight producer packages and all 18 historical exports (Table~4). They verified nine parent agreements and six parent--successor links and classified three exports as stop records. Verifier B's additional fields also matched the expected values derived from the source records.

\begin{figure*}[tp]
\centering
\begin{tikzpicture}[
  font=\small,
  heading/.style={anchor=west,inner sep=0pt,font=\small\bfseries},
  panel/.style={anchor=north west,draw=black!55,rounded corners=2pt,
                align=left,text width=7.42cm,inner sep=7pt},
  pathlabel/.style={anchor=north west,inner sep=0pt,align=left}]
  \node[heading] at (0,0) {A. Compare complete paths};
  \node[heading] at (8.52,0) {B. Compare path components (SFVP)};
  \node[panel,fill=blue!4] at (0,-.34)
    {1.\quad\texttt{parent-trust.json}\\[4pt]
     2.\quad\texttt{parent/assessment.json}};
  \node[panel,fill=teal!5] at (8.52,-.34)
    {1.\quad\texttt{parent/assessment.json}\\[4pt]
     2.\quad\texttt{parent-trust.json}};
  \node[pathlabel] at (0,-2.08)
    {The hyphen sorts before the slash.};
  \node[pathlabel] at (8.52,-2.08)
    {\texttt{parent} sorts before \texttt{parent-trust.json}.};
\end{tikzpicture}
\caption{Two ways to sort the same file paths. The original ambiguity concerned whether to compare the paths as strings (A) or one component at a time (B). The SFVP wrapper uses the second rule. The order changes without altering the files or their signatures.}
\label{fig:handoff-2}
\end{figure*}

The 28-case challenge set produced two expected acceptances, 25 refusals and one pending-source-proof result. Supplement Table S9 records each control or transformation, both decisions, and the observed completion or first diagnostic. Role substitution reached signer-role validation, insufficient reserves reached account checks, and substituted scientific output reached reconstruction. The unsafe-member case added a symbolic link without changing regular-file content; both verifiers refused the link. We identified the first check that stopped each case during a later replay. That replay could not recover the original timing information.

\begin{table*}[tp]
\centering\footnotesize
\caption*{Table 4 $\vert$ Evaluation sets and outcomes. Some sets share inputs or checks. The account experiments in the last two rows are separate from the nine handoffs. All payments used synthetic units.}
\begin{tabularx}{\textwidth}{@{}P{0.23\textwidth}P{0.19\textwidth}P{0.3\textwidth}Y@{}}
\toprule
\textbf{\textbf{Evaluation set}} & \textbf{\textbf{Scheduled units}} & \textbf{\textbf{Observed outcomes}} & \textbf{\textbf{Evidence scope}} \\
\midrule
Source-offline handoff & 9 configurations & 6 completed successors; 3 stops; 0 source queries after shutdown & Preserved-evidence handoff \\
Producer compatibility & 8 packages, 2 verifiers & 8 packages verified by each; shared bindings agree & Cross-implementation compatibility \\
Historical exports & 18 packages, 2 verifiers & Both agreed on 9 parents, 6 lineages and 3 stop records & Classification of earlier records \\
Original adverse cases & 45 constructed inputs & 42 refused; 3 pending & Initial adverse-case coverage \\
Fixed semantic cases & 28 constructed inputs & 2 verified; 25 rejected; 1 pending & Targeted rule and first-check evidence \\
Generated-input campaign & 2,200 recipe/input pairs & 1,897 invalid refused; 200 valid accepted; 103 inapplicable & Finite mutation/transport coverage \\
Recovery after interruption & 5 cases per ledger & All 10 preserved balances. No payment occurred twice. & Tested interruption points \\
\addlinespace[2pt]
Account dispatch & 1 comparison, 2 SQLite destinations & Each paid 1,053,685 units once. STOP blocked dispatch even for a CONTINUE request. & Two verifiers checked the source agreement \\
Executor consent & 2 accounts on 2 EVM ledgers & All 4 refused stale approval and paid 100 units once after fresh consent. & A trusted observer supplied the digest. Only the SFVP derivative required assessment. \\
\bottomrule
\end{tabularx}
\end{table*}

The separate set of 45 adverse cases produced 35 parent refusals, seven successor-record refusals and three pending decisions. When the institutional service omitted the check on a signer's role, it accepted forged consent. In other tests, an earlier check of the file hash detected a change to the payment amount before the software reached the accounting rule.

\subsection{Responses to damaged and structurally altered inputs}

Both verifiers rejected all 1,000 payload-corruption cases and all 897 applicable cases with changes to structured inputs. Both accepted the 200 transport controls that preserved the extracted bytes. The remaining 103 planned changes to structured fields did not apply to their assigned inputs. We retained those cases in the schedule. Thus, 2,097 applicable cases matched their rule-based expectations within one 2,200-case schedule. No unexplained outcome, crash, timeout or checked-output mismatch was reported.

File-integrity or parsing checks detected the payload corruptions and most changes to structured inputs. When an early check stopped an input, that case gave no evidence about later financial checks. The fixed cases in Table S9 show which inputs reached those checks. Replaying the same 2,200 scheduled cases from a fresh copy reproduced which cases applied and how the verifiers classified them.

\subsection{Recovery of balances and event histories}

Across the ten interruption tests, the source payment remained settled, the destination required fresh consent for the follow-up, and the accounting conserved each party's funds. Retrying the tested import and settlement operations did not duplicate their financial effects. Pending EVM transactions had no state effect before mining; losing a response after inclusion did not undo the committed transaction. After a controlled restart, the operator could reconcile the recorded transactions with the restored ledger state.

A lost response could nevertheless leave the adapter's in-memory event history incomplete. The receipts and balances read from the ledger confirmed which payments had occurred. They did not recover every event needed for a new export. We did not establish whether the next service could reconstruct the entire history after a lost response or whether every interrupted task could eventually finish.

\subsection{Metadata checks}

Adding a permitted description left the signed agreement and evidence intact. The verifier refused changes to protected fields and rejected invalid annotation packages. Of the required metadata checks, 63 passed and three were skipped. Of the recommended checks, 163 passed, three failed and six were skipped. The wrapper named no publisher and gave a review status in the licence field without specifying reuse terms. Additional tests removed copies of metadata descriptions and checked the workflow records against specific editions of the profile. These checks do not certify full RO-Crate or Workflow Run conformance, establish that the data meet all principles for findability, accessibility, interoperability and reusability (FAIR) \citep{fairPrinciples}, or validate the scientific findings.

\subsection{Local execution cost}

We used the transaction inputs, receipts and retained ABI to classify all 90 original transactions in Table~5. Failed transactions were classified separately from successful calls. The receipt identity includes the route and node session as well as chain and transaction hash, preserving distinct local ledgers.

\begin{table}[tb]
\centering\footnotesize
\caption*{Table 5 $\vert$ Gas used by each type of transaction in the original local EVM run. Each transaction appears once. The later recovery tests used separate transactions.}
\begin{tabularx}{\columnwidth}{@{}Yrr@{}}
\toprule
\textbf{Operation} & \textbf{Count} & \textbf{Gas} \\
\midrule
Contract deployment & 6 & 29,807,088 \\
Reverted transaction & 20 & 1,345,644 \\
Successful settlement & 5 & 1,063,895 \\
Successful stage acceptance & 3 & 2,815,442 \\
Assessment & 5 & 664,336 \\
Programme creation & 6 & 937,995 \\
Continuation decision & 3 & 400,178 \\
Deposit & 10 & 1,743,262 \\
Execution & 15 & 2,685,892 \\
Evidence submission & 5 & 623,260 \\
Control transfer & 10 & 752,438 \\
Successful successor acceptance & 2 & 2,953,079 \\
\textbf{Total} & \textbf{90} & \textbf{45,792,509} \\
\bottomrule
\end{tabularx}
\end{table}

We matched all 90 transactions to their receipts. In each case, the operation we identified from the inputs agreed with the saved record.

Each deployment used 4,967,848 gas. The two successor acceptances used 1,476,520 and 1,476,559 gas, and each of five settlements used 212,779 gas. The deployed contract code occupied 22,707 bytes, leaving 1,869 bytes below the 24,576-byte limit in Ethereum Improvement Proposal 170 (EIP-170) \citep{eip170}. The gas counts include deployment. Without institutional costs or public-network prices, we could not compare total costs.

\subsection{Dispatch, executor consent and follow-up settlement}

After shutdown, both verifiers accepted the source agreement and the two linked follow-up records. The stop recommendations in Section~5.1 were advisory. In the dispatch test, the adapter enforced the project account's recorded STOP even when the request said CONTINUE. When both specified CONTINUE, the adapter sent one request.

Each SQLite destination paid 1,053,685 synthetic units once. Both applied the same funding rules and recorded the same terms, accounting entries and evidence commitments. Neither queried the source. The local EVM linked the owner's decision to the prior agreement, checkpoint and proposed terms.

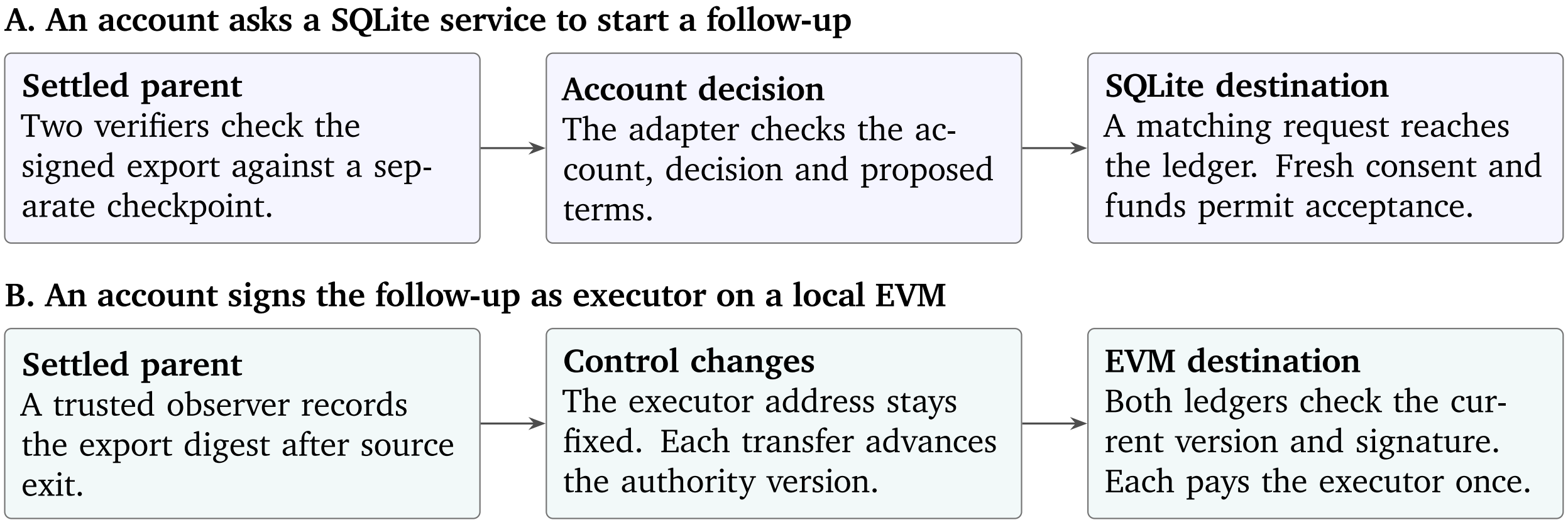
\begin{figure*}[tp]
\centering
\begin{tikzpicture}[
  font=\small,
  head/.style={anchor=west,inner sep=0pt,font=\small\bfseries},
  box/.style={anchor=north west,draw=black!55,rounded corners=2pt,align=left,
              text width=4.65cm,minimum height=2.0cm,inner sep=5pt},
  arrow/.style={semithick,draw=black!70,-{Stealth[length=1.8mm]}}]
  \node[head] at (0,0) {A. An account asks a SQLite service to start a follow-up};
  \node[box,fill=blue!4] (a) at (0,-.32)
    {\textbf{Settled parent}\\Two verifiers check the signed export against a separate checkpoint.};
  \node[box,fill=blue!4] (b) at (5.7,-.32)
    {\textbf{Account decision}\\The adapter checks the account, decision and proposed terms.};
  \node[box,fill=blue!4] (c) at (11.4,-.32)
    {\textbf{SQLite destination}\\A matching request reaches the ledger. Fresh consent and funds permit acceptance.};
  \node[head] at (0,-2.90) {B. An account signs the follow-up as executor on a local EVM};
  \node[box,fill=teal!5] (d) at (0,-3.22)
    {\textbf{Settled parent}\\A trusted observer records the export digest after source exit.};
  \node[box,fill=teal!5] (e) at (5.7,-3.22)
    {\textbf{Control changes}\\The executor address stays fixed. Each transfer advances the authority version.};
  \node[box,fill=teal!5] (f) at (11.4,-3.22)
    {\textbf{EVM destination}\\Both ledgers check the current version and signature. Each pays the executor once.};
  \draw[arrow] (a.east) -- (b.west);
  \draw[arrow] (b.east) -- (c.west);
  \draw[arrow] (d.east) -- (e.west);
  \draw[arrow] (e.east) -- (f.west);
\end{tikzpicture}
\caption{Two roles for an account at handoff. In the dispatch experiment (A), the account could trigger a request. The SQLite service still required consent and funds. In the executor experiment (B), both EVM ledgers checked the account's authority version. Only the SFVP derivative required a signed assessment before payment.}
\label{fig:handoff-3}
\end{figure*}

Figure~\ref{fig:handoff-3} compares dispatch with execution. Each of the four account and ledger pairs required fresh executor consent. Each destination paid the executor account 100 synthetic units once and refused a second settlement. These tests were separate from the six funded handoffs in Section~5.1.

\subsection{Control of the executor account}
\label{sec:onchain-labs-handover}

In the local Onchain Labs test, the SFVP contract derivative paid the Lab account under owner A at authority version~1. After source shutdown, the destination checked the export against the observer's digest. It recreated the account and matched its address to the source receipt.

The LabNFT copy recorded three transfers. When B took control at version~2, the ledger refused A's earlier approval for the follow-up. When A regained control at version~3, the ledger still refused that approval. At version~4, B again controlled the account and initially withheld consent. Each refusal left the new stage absent, the parent and import nonce unused, and all 100 synthetic units available.

B then gave fresh consent. The destination accepted the agreement and, after assessment, paid the same account once. The reserve fell to zero. Supplement S4.6 identifies both receipts.

\section{Discussion}

\subsection{What can a new sponsor verify about earlier work?}

After the paying service shut down, the receiving service could still trace the payment to the signed agreement and the assessor's decision that the work was complete. On each route, the source recommended stopping twice. The receiving parties stopped in one case and funded a follow-up in the other. Both decisions left the original payment intact. The test showed that the receiving parties controlled new spending. We fixed the cases in advance, so they give no estimate of how often sponsors would disagree with a recommendation.

Records of a workflow run can show which procedure ran, which inputs it used and which results it produced \citep{cwlProv,workflowRunPaper}. A record can also show that a request to run the workflow was approved \citep{fiveSafes}. What mattered for the next sponsor was whether the approved work, the assessment and the payment all belonged to the same agreement. Earlier systems linked research agreements to shared assets or funding decisions to execution histories \citep{dvre,autonomousSoftwareOrg}. The signed export preserved the link between the assessment and payment for the sponsor who took over.

The receiver's conclusion depended on whom it trusted to identify the original service and its participants. A provenance record can name the responsible party, and a signature can establish what that party asserted \citep{provO,vcDataModel,eip712}. In our tests, one project created both the package and the trust file. Their agreement showed consistency with the chosen checkpoint. An independent sponsor would also need to authenticate the checkpoint supplier and recognize the original participants' roles. An approved importer could falsely attest that an earlier task qualified. Fresh signatures and sufficient funds for the follow-up would leave that error undetected. A deployment therefore needs to identify who supplies the checkpoint and who may attest to the earlier settlement.

The receipt established who was paid. To understand why the fee was due despite an inconclusive result, the next sponsor needed both the terms, which specified the work, and the assessment, which confirmed its completion. Registered Reports make a related distinction by evaluating the methods before the direction of the result is known \citep{registeredReports}. All nine end-to-end handoffs used an inconclusive assessment and a zero bond. In separate tests, both ledgers paid the agreed fee once for each of the three outcome labels when the assessor confirmed compliance. Under the agreed forfeiture rule, a final sanction returned the fee shares to the funders and divided the forfeited bond between them (Supplement S4.2).

The sign test treats each penguin as an independent observation, although the field study sampled paired adults from marked nests \citep{palmerStudy}. Measurements from birds in the same nest may be correlated.

\subsection{What the verifier disagreement revealed}

The two verifiers received the same files. One accepted the recorded inventory and the other rejected it because they applied different rules for sorting filenames. Even when two programs agree on which files belong in the record, a difference in the order of filenames can make them calculate different hashes for the same list. BagIt requires payload manifests to list file paths and checksums; Workflow Run RO-Crate adds descriptions of what ran and what it produced \citep{bagit,workflowRunPaper,workflowRunCrate}. The file-order rule belongs to the SFVP wrapper. An encoder test that includes both a nested path and a hyphenated filename can distinguish the two interpretations shown in Figure~2.

Both verifiers could make the same error because their developers had seen prior code, used shared libraries and worked within the same project. Most altered inputs failed an early check, so they tell us little about the rules that would have run next. For a role, amount or checkpoint rule, the strongest evidence is a case that reaches that check and would pass if it were absent. Repeating the frozen schedule verifies computational reproducibility of those cases. A separately governed implementation and independently constructed cases would test broader interpretation and adoption \citep{sandveRules,stoddenReproducibility,academiesReproducibility}.

\subsection{When execution on a ledger adds value}

The handoff also worked when both services used SQLite. A conventional database could preserve the signatures, save each payment and its receipt together, and recover the balances after a restart. The matched results do not identify a blockchain requirement for verifying past settlement. Execution on an EVM may be useful where new funds are already held in contracts and the receiving parties need the contract to enforce current consent and reserves. This matches the narrower use of distributed ledgers for selected rules in hybrid information systems and the importance of who controls the writes and whom the participants trust \citep{informationEcosystem,wustBlockchain}. Public consensus finality was outside the tested EVM proof. A second destination can also use the same historical agreement to fund a different follow-up. A sponsor that requires one exclusive continuation would need a shared rule and a service that enforces it.

A contract can check who sent a message and when the next service may act. Whether the message accurately describes work performed elsewhere is a separate question, as earlier systems for coordinating services illustrate \citep{tabs,restChain}. For this profile, an approved attestation can permit consideration of a source settlement, while the destination independently checks who can spend its new funds. That design reduces what the receiving contract must process but asks its participants to trust the agreed importer and checkpoint. The analogy to contractual allocation in supply chains is that a feasible allocation establishes an executable rule, not an economically optimal one \citep{blockchainAsPartner}. The EVM receipts measure gas consumed by contract operations. Comparing the total cost of operating the two services would also require staffing, hosting, checkpoint administration and recovery costs.

\subsection{What financial recovery leaves unresolved}

After an interruption, an operator could compare receipts with the balances on the ledger to determine who had been paid, even when the adapter had lost the acknowledgement. To create a new portable export, the operator may also need the missing decision or execution event and its link to the rest of the history. PROV-O and the Common Provenance Model describe how to record these links, while workflow repair research addresses how to continue an unfinished process after a disruption \citep{provO,commonProvenance,contractRepair}. Neither provides the events that this adapter did not retain. A stronger recovery test would reconstruct the export after an interruption and ask a second service to verify it.

\subsection{What an independent operator could verify}

Readers can use the public measurements and the equations in Supplement S3 to recalculate the prediction errors and the two scientific outcomes. The public integration release lets readers verify the dispatch and executor receipts (Supplement S4.5 and S4.6). We used the retained study records to check the original signatures and repeat the 2,200 scheduled cases.

Repeating the handoff across organizations would require a second operator to obtain an authenticated checkpoint independently, verify the exported evidence after shutdown and complete payment using its own participants and funds \citep{pengReproducible,stoddenReproducibility,academiesReproducibility}. Varying the accepted source and role histories would test how the receiver applies its trust policy.

\subsection{What a project account can authorize}

An account address can identify the recipient of a past payment even when a different person now controls the account. In the dispatch comparison, the account owner's decision initiated a request to SQLite. In the executor comparison, the receiver had to determine who could assent on behalf of a party named in the agreement. When the original owner regained control, an old approval and a new one could both carry that owner's signature. The receiver needed to know during which period of ownership the approval was issued. The account identifies its current owner, and a transfer ends the previous owner's authority at once \citep{leeOnchainLabsPaper}. Whether an approval from an earlier period still counts is a rule of the receiving agreement. Binding consent to the authority version gave the receiving ledger a way to apply that rule to both accounts.

The LabNFT copy advanced the authority version on transfer. A platform with other ways to change signing authority would need to account for those changes as well. A further cross-service test would ask an institutional receiver to verify the executor's authority against independently authenticated state at a specified block.

\section{Conclusion}

After the paying service shut down, the signed records and a separately supplied checkpoint let the receiver verify which work earned a payment and who received it. The source could recommend stopping. The receiving parties could still authorize a follow-up with fresh signatures and deposits. The recorded authority epochs, fee shares and payment amounts matched across all eight comparisons. Each service checked its own participants' signatures. In the separate executor experiment, the payment address stayed fixed as control passed between owners. The receiving ledger required approval from the current period of control even when a former owner regained control. A test across organizations would require an independently authenticated checkpoint and a separate receiving operator.

\section*{Abbreviations}

{\small \textbf{ABI} application binary interface. \textbf{BPMN} Business Process Model and Notation. \textbf{CSV} comma-separated values. \textbf{D-VRE} Decentralized Virtual Research Environment. \textbf{EIP} Ethereum Improvement Proposal. \textbf{ERC} Ethereum Request for Comments. \textbf{EVM} Ethereum Virtual Machine. \textbf{FAIR} findable, accessible, interoperable and reusable. \textbf{JSON} JavaScript Object Notation. \textbf{NFT} non-fungible token. \textbf{PROV-O} PROV Ontology. \textbf{RO-Crate} Research Object Crate. \textbf{SHA-256} Secure Hash Algorithm with 256-bit output. \textbf{SFVP} Scientific Funding and Verification Protocol. \textbf{ZIP} archive-file format.\par}

\section*{Declarations}

\subsubsection*{Data and code availability}

We obtained the Ad\'{e}lie penguin measurements from the palmerpenguins R package \citep{palmerPenguins}. The original measurements are available from the Environmental Data Initiative \citep{palmerAdelieData}. \citet{palmerStudy} describe field sampling and the ecological analysis. Supplement S3.1 links the exact data file used for both evaluations.

The code and settlement receipts for both account experiments are available at \href{https://github.com/VibeCodingScientist/sfvp-OCL-integration/tree/d074e9d373ce5385cd00be91c884d4732b8f019f}{commit \texttt{d074e9d}}.\\
\href{https://github.com/VibeCodingScientist/sfvp-OCL-integration}{\texttt{https://github.com/VibeCodingScientist/}\\
\texttt{sfvp-OCL-integration}}

Readers can check the receipts offline. Repeating the full integrations requires the additional sources listed in Supplement S4.5 and S4.6. The release excludes the nine main handoff records and the 2,200-case test suite.

\subsubsection*{Competing interests and funding}

All authors conducted this research as part of their regular employment at Molecule AG and received no additional fees or payments for this work.

\subsubsection*{Ethics and source-data notice}

This work reuses historical public animal measurements and involves no new animal sampling or intervention. The Creative Commons CC0 dedication applies to the penguin measurements.

\subsubsection*{Declaration of generative AI and AI-assisted technologies in manuscript preparation}

ChatGPT and Codex assisted with the literature search, manuscript editing, figure preparation and typesetting. They also assisted with writing and testing the study code.

\bibliography{references}

\clearpage
\renewcommand{\RunningTitle}{SFVP handoff profile \textbar{} Supplementary Information}
\setcounter{section}{0}
\renewcommand{\thesection}{S\arabic{section}}
\renewcommand{\theHsection}{supplement.\arabic{section}}

\twocolumn[{%
  \raggedright
  {\titlefont Supplementary Information\par}
  \medskip
  {\large SFVP handoff profile\par}
  \bigskip
}]
\pdfbookmark[0]{Supplementary Information}{supplement}

\section{Terminology and admission rules}

A parent is a completed, assessed and settled task. A successor is a distinct agreement with fresh consent and local reserves. A lineage record links the successor agreement to its settled parent. A stop record documents the decision to leave the earlier payment in place without funding another task. The controller authorizes current actions, the executor performs the task, the assessor issues a later assessment, and funders reserve the accepted fee. An increasing authority epoch prevents a returned controller from reusing an obsolete credential.

The producer assembles the evidence package. The verifier checks the package against the identities and checkpoint in a separate trust file. If the destination proceeds, its approved importer signs a statement that the earlier task passed verification. The destination checks that signature before accepting a follow-up. For an institutional source (T0), the verifier checks a history signed by the operator. For a local Ethereum Virtual Machine source (T1), it checks the ledger evidence against a previously accepted checkpoint. A valid signature identifies who made a claim. The receiver must still decide whether to trust the source, and the new participants must authorize any further spending.

The 60 acceptance signatures comprise two funders, the executor and the controller for each of 15 stages. Assessor, importer and service-history messages have separate roles and denominators. The reported direct signature audit maps every stage acceptance to its message, role, signer, commitment and epoch.

\subsection{Predicate groups and evaluation order}

\begin{table*}[tp]
\centering\footnotesize
\caption*{Table S1 $\vert$ Rules used to check a handoff. A rule number can cover several checks. Sections S1.2--S1.6 specify which records, signatures and changes of state each rule concerns. The order of the rows does not specify the order in which the software runs the checks.}
\begin{tabularx}{\textwidth}{@{}P{0.1\textwidth}P{0.25\textwidth}Y@{}}
\toprule
\textbf{\textbf{ID}} & \textbf{\textbf{Concern}} & \textbf{\textbf{Requirement}} \\
\midrule
P01 & Safe representation & Bounded regular files and safe paths; strict JSON; canonical encoding; exact integer and address types. \\
P02 & Committed inventory & Exact parent/lineage inventory, byte sizes, file hashes and sealed file map. \\
P03 & External policy and identities & Separately provisioned source/destination pins, versions, roles, domains, policy and code/data identities. \\
P04 & Source checkpoint & Checkpoint bindings, operator signatures and ordered institutional history or the declared native-header scope. \\
P05 & Original assent & Low-s typed signatures, payload and ABI commitments, original role identities and accepted terms. \\
P06 & Current authority and replay & Epochs, deadlines, nonces, capabilities, action/state order and destination-local import replay. \\
P07 & Financial state & Per-party reserves, bond/fee conservation, original beneficiary, settlement count and financial projections. \\
P08 & Native evidence & Transaction, calldata, receipt and code consistency within the accepted local checkpoint. \\
P09 & Scientific replay & Exact rational reconstruction from the pinned CSV and plan, preserving the original outcomes. \\
P10 & Economic and assessment context & Exact conditional utilities, accepted economic/audit/assessment commitments, and compliance distinct from outcome. \\
P11 & New assent and resources & Fresh ordered funder/executor/controller consent, importer decision and available local funds. \\
P12 & Parent--child relationship & Exact parent/child identity and scientific linkage; original funder order and earned source payment preserved. \\
P13 & Stop semantics & No successor identity, acceptance, workflow, reserves or entitlement is created by a stop record. \\
P14 & Metadata claims & Pinned offline context and supported graph, provenance, run, rights and profile declarations. \\
P15 & Descriptive wrapper & Exact core inventory in path-component order, sourced unsigned annotations and no merging of authority. \\
\bottomrule
\end{tabularx}
\end{table*}

For each condition in Table S1, we recorded where the software checked it and which arguments it used (Table S14). The first failure depends on the order in which the software runs the checks. A missing file can prevent the verifier from starting. A verifier that runs can return a pending decision if evidence of the source is missing.

Historical assent is evaluated under the original acceptance roles and epoch. Future actions require current authority. The wrapper cannot replace either. T0 operator honesty, T1 checkpoint scope, importer honesty, incomplete hidden histories and destination-local consumption of a parent digest delimit the guarantee.

\subsection{Record identities and the six compared bindings}

The parent manifest identifies the source instance, source kind, source commit and signing domain; programme and stage; original terms, evidence and assessment; code and policy identities; outcome, compliance and terminal accounting; and ordered original funders and shares. A source programme/stage identifier is qualified by its source/domain, rather than treated as a global unqualified integer. A successor has a distinct stage identity in the destination programme/domain. Its signed predecessor reference is the parent manifest digest, not a fictitious locally executed parent stage.

\begin{table*}[tp]
\centering\footnotesize
\caption*{Table S2 $\vert$ Six fields that both verifiers report about the earlier agreement. We compared each field with the source records and checked verifier B's additional fields separately.}
\begin{tabularx}{\textwidth}{@{}P{0.2\textwidth}P{0.22\textwidth}Y@{}}
\toprule
\textbf{\textbf{Field}} & \textbf{\textbf{Definition}} & \textbf{\textbf{Bound object or allowed value}} \\
\midrule
\texttt{parentDigest} & Canonical SHA-256 of \texttt{parent.json} & The parent manifest, including its original obligation and payload-file map \\
\nolinkurl{checkpointDigest} & Canonical SHA-256 of the checkpoint object & The separately accepted source reference defined in S1.3 \\
\nolinkurl{parentEvidenceHash} & Accepted parent's canonical scientific-evidence commitment & Must match the source submission, replayed evidence and successor's prior-evidence field \\
\nolinkurl{parentPolicyHash} & Canonical digest of parent-eligibility policy & Requires compliance, settled status 4 and settlement count 1; all three scientific labels allowed \\
\texttt{proofTier} & Source-proof mode & \texttt{T0} for institutional history or \texttt{T1} for local EVM checkpoint evidence \\
\texttt{sourceKind} & Execution source type & \texttt{institutional} or \texttt{evm}, consistent with the proof tier \\
\bottomrule
\end{tabularx}
\end{table*}

Canonical JSON uses UTF-8, sorted object keys, ASCII escaping, compact separators, no trailing newline, no duplicate keys, no nonfinite values and no floating-point numbers. Boolean values are not accepted where integer quantities are required. Scientific fractions are reduced numerator/denominator objects with positive denominators. Object digests are lower-case, \texttt{0x}-prefixed SHA-256; file checksums are bare lower-case SHA-256. Deployed EVM code hashes and EIP-712/ABI signing hashes use Keccak-256 where specified. Addresses are checked as 20-byte values before case-insensitive comparison. Signatures use secp256k1, low-s encoding and v equal to 27 or 28.

\begin{minipage}{\linewidth}
The canonical form of the audit probability \texttt{q} is \texttt{\{"d":1,"n":1\}}. Its 13 bytes in hexadecimal are \nolinkurl{7b2264223a312c226e223a317d}. There is no space or trailing newline. Their SHA-256 is \nolinkurl{c76d53e0751a16e254f7839fc2656609d0a3ca71951b1795f283e19b25203952}.
\end{minipage}

To check key ordering and character escaping, assign the letter \'{e} to key \texttt{z} and the array \texttt{[2,1]} to key \texttt{a}. The canonical string is \verb|{"a":[2,1],"z":"\u00e9"}|. Its SHA-256 digest is \nolinkurl{6793d9a4404421ee0f4501f06deeb5508e33e9957ff30cc3443f3ab031f5a6d4}. This example tests the encoding convention only.

A parent package has exactly twelve regular files: \texttt{parent.json}, \texttt{source.json}, \texttt{science.json}, \texttt{data.csv}, \nolinkurl{data-plan.json}, \nolinkurl{ro-crate-metadata.json}, \nolinkurl{ro-crate-context.jsonld}, \texttt{workflow.py}, \nolinkurl{economics.json}, \texttt{audit.json}, \nolinkurl{assessment.json}, and \texttt{seal.json}. The parent profile bounds the package to 16 MiB, each file to 8 MiB, JSON entries to 16,384 and nesting to 32 levels. Links, traversal, absolute paths, hidden extra files and network context resolution are refused. The parent manifest's file map covers the ten payloads other than the manifest and seal; the seal inventory covers all eleven files other than itself. Each inventory entry records path, bytes and SHA-256. These separate commitments avoid a self-hash cycle.

A source-qualified programme and stage identify the historical agreement; \texttt{parentDigest} identifies a particular canonical manifest. Both native services index a consumed import by the latter and check the importer nonce separately. In the repeated-parent case in Table S9, the successor identifier and signatures were renewed but the parent digest was reused. The refusal therefore demonstrates local replay protection for that manifest. The frozen policy accepts an exact source checkpoint. Its inventory binds the raw bytes of the parent manifest; changing those bytes breaks the original inventory match, even if a serialization-only change leaves the canonical object digest unchanged. No pair of distinct, admissible exports of the same logical stage under changed checkpoints was tested; the result establishes neither their admissibility nor refusal.

The source evidence includes original signed actions, authority history, assessment and accounting. Supplied financial projections are compared with reconstructed history, not accepted on their own. The supported scientific profile reconstructs the data plan and input CSV independently; the packaged producer workflow is not executed merely because it was received.

\subsection{Signed messages and externally accepted checkpoints}

The tested EIP-712 domain uses the name \texttt{SFVP}, version \texttt{0.1}, chain identifier 31337 and the respective service/contract address as verifying-contract identity. An original signature is verified against its historical domain, role and epoch, while a new destination action uses its current domain and epoch.

\begin{table*}[tp]
\centering\footnotesize
\caption*{Table S3 $\vert$ Fields covered by each signature, in the order used to encode the message. For 32-byte hashes, the definition of the field determines whether to use SHA-256 or Keccak.}
\begin{tabularx}{\textwidth}{@{}P{0.21\textwidth}P{0.49\textwidth}Y@{}}
\toprule
\textbf{\textbf{Primary type}} & \textbf{\textbf{Ordered fields}} & \textbf{\textbf{Signer and interpretation}} \\
\midrule
\texttt{SFVPAction} & \texttt{programmeId}, \texttt{stageId}, \texttt{actionHash}, \texttt{payloadHash}, \texttt{executionHash} (all bytes32); \texttt{epoch}, \texttt{nonce}, \texttt{deadline} (uint256) & The role-specific participant; original acceptance or a new authorized action \\
\nolinkurl{SFVPCheckpoint} & \nolinkurl{inventoryDigest}, \texttt{sourceDigest}, \texttt{parentStageId}, \texttt{terminalHash} (bytes32); \texttt{sequence}, \texttt{blockNumber} (uint256); \texttt{blockHash}, \texttt{codeHash} (bytes32) & The source operator named by the external trust input \\
\nolinkurl{ImportDecision} & \texttt{parentDigest}, \nolinkurl{childTermsHash}, \texttt{programmeId}, \texttt{stageId}, \nolinkurl{sourceCheckpointDigest}, \nolinkurl{trustPolicyHash}, \nolinkurl{parentEvidenceHash}, \nolinkurl{parentPolicyHash} (bytes32); \texttt{epoch} (uint256); \texttt{proofTier} (uint8); \texttt{expiry}, \texttt{nonce} (uint256) & Destination-approved importer; binds asserted parent eligibility to this destination agreement \\
\texttt{SFVPReceipt} & \texttt{recordHash} (bytes32), \texttt{sequence} (uint256), \texttt{previous} (bytes32) & Institutional operator; links a signed operation into its retained history \\
\bottomrule
\end{tabularx}
\end{table*}

For \texttt{SFVPAction}, \texttt{actionHash} is Keccak-256 of the UTF-8 action name, \texttt{payloadHash} is SHA-256 of canonical JSON, and \texttt{executionHash} is Keccak-256 of the ordered ABI encoding. The authorization envelope retains these eight message fields, the canonical payload bytes and the 65-byte signature. For original acceptance the exact action names are \texttt{accept-funder} (each contributing funder in terms order), \nolinkurl{accept-executor} (executor) and \nolinkurl{accept-controller} (current controller). For a successor the corresponding signed names are \nolinkurl{successor-funder}, \nolinkurl{successor-executor} and \nolinkurl{successor-controller}, in the same role order and using the child's terms. These lower-case, hyphenated strings are the inputs to \texttt{actionHash}. The recorded operation name \nolinkurl{accept-successor} is not a participant's signed action name; the importer signs the separate \nolinkurl{ImportDecision} type.

The initial controller signs \nolinkurl{create-programme}; the named funder signs \texttt{deposit} and \texttt{refund}; the named executor signs \texttt{deposit-bond} and \texttt{withdraw-bond}. The current controller signs \texttt{transfer}, \texttt{capability} and \texttt{decision}; the agent named in the capability signs \texttt{execute}; the accepted executor signs \texttt{submit} and the assessor signs \texttt{assess}. Cancellation requires \texttt{cancel-funder} from each funder, \nolinkurl{cancel-executor} from the executor and \nolinkurl{cancel-controller} from the current controller.

\begin{minipage}{\linewidth}
The stage payload uses the following ABI field order.

\begin{Verbatim}[fontsize=\footnotesize,breaklines=true,breakanywhere=true]
programmeId bytes32; stageId bytes32; version uint256;
previousStageId bytes32; previousEvidenceHash bytes32;
executor address; assessor address; controller address;
fee uint256; bond uint256; taskBudget uint256;
protocolHash bytes32; assessmentPolicyHash bytes32;
sanctionMode uint8; economicsHash bytes32;
auditPolicyHash bytes32; continuationHash bytes32;
deadline uint256; funders address[]; feeShares uint256[];
parentDigest bytes32; parentPolicyHash bytes32;
sourceCheckpointDigest bytes32; trustPolicyHash bytes32.
\end{Verbatim}
\end{minipage}

The encoding uses these individual values in order, without an outer struct offset. Ordinary initial stages require the final four imported-parent fields to be zero. A successor signs all four nonzero parent/policy references, sets \nolinkurl{previousStageId} to zero rather than creating a false local parent, sets \nolinkurl{previousEvidenceHash} to the verified parent evidence, and sets \nolinkurl{continuationHash} to \nolinkurl{parentPolicyHash}. \nolinkurl{childTermsHash} is canonical SHA-256 of all new terms. New funders, executor, controller and assessor may differ from the parent parties; the original contributors and their ordering remain unchanged in the parent. The executor may not also be a contributing funder under the configured sanction model. These policy capabilities are distinct from the specific actors and parameter settings exercised in an evaluation.

In case 01-ie (Table S6), we checked the first funder's signature on the successor agreement. The canonical JSON payload occupied 1,530 bytes and the ABI encoding occupied 960 bytes. The fields \texttt{payloadHash} and \nolinkurl{childTermsHash} have the same SHA-256 value because each covers the complete successor terms.

\begin{Verbatim}[fontsize=\footnotesize,breaklines=true,breakanywhere=true]
actionHash (successor-funder)
0xa0714e99a7b0719bb6d2037d31e359d53c4b004b45fa21df11b10ada78a28965
payloadHash = childTermsHash
0xd241cd3531ad188373c67c3e38fd5a47ad63194b72d8b4fc02bf4d679767f143
executionHash (Keccak-256 of the ABI bytes)
0x37d92fd6776802a73fbcfc59ff45f9252767c8818b36a5c7828d28d25819edeb
\end{Verbatim}

Both retained JSON encoding functions reproduced the same bytes for this payload. A separate encoding and Keccak calculation matched the signed execution commitment, and the ABI bytes matched the first argument in the retained EVM calldata. Both verifiers classified this lineage as verified. Only B returned the additional fields for the successor. These byte checks did not rerun either complete verifier or create another transaction.

The checkpoint's \texttt{sourceDigest} commits to canonical \texttt{source.json}. In T0, \texttt{terminalHash} and \texttt{sequence} identify the final retained operator-signed record, while \texttt{blockNumber} and \texttt{blockHash} are zero. In T1, \texttt{terminalHash} is the successful settlement transaction hash, \texttt{sequence} is zero, and \texttt{blockNumber}/\texttt{blockHash} identify the accepted header at or after settlement and any retained later advisory operation. Exported successful canonical operations must fall at or before that header. The pinned runtime code hash must match. Consistency with that attested header is not proof of receipt-trie inclusion or consensus finality.

The original service saved its records before shutdown. After the source worker exited, the test software used the operator's test key to sign the checkpoint. It wrote the signed checkpoint to the package seal and the same checkpoint values to a separate trust file. Both came from the same project. An independent receiver would need to authenticate the trust file's origin.

The file identifies the source instance, type, commit, domain, operator and code. It specifies the checkpoint, parent and trust policies, data and plan hashes, and permitted roles. These include the original and current controllers, funders, executor and assessor. Parent eligibility requires \texttt{compliant=true}, \texttt{status=4}, \texttt{settlementCount=1}, and permits scientific outcomes 0 (supported), 1 (\texttt{not\_supported}) and 2 (inconclusive). The source recommendation is advisory. Each destination tracks its own use of a parent digest. The trust policy expressly assumes source honesty and pinned-importer enforcement, and does not claim receipt inclusion or global exclusive succession.

The importer signs a message in the \nolinkurl{sfvp72-import/1} envelope. Its numeric \texttt{proofTier} is 0 for T0 and 1 for T1; unsupported values fail. The destination domain, epoch, expiry and fresh nonce bind the decision to its intended use. The EVM function is \texttt{acceptSuccessor(bytes data, Auth[] a, ImportDecision d, bytes signature)}, not an unrestricted generic operation. The gate checks the import signature and commitments together with the new participant signatures, available reserves and replay state. The full scientific/source verification is performed off chain before the approved importer signs.

\subsection{Logical transitions, accounting and extension limits}

\begin{table*}[tp]
\centering\footnotesize
\caption*{Table S4 $\vert$ Handoff transitions and effects. Names in the first column are explanatory phases, not additional wire-level state codes. Verification decisions and transactional state changes are separate operations.}
\begin{tabularx}{\textwidth}{@{}P{0.19\textwidth}P{0.22\textwidth}P{0.29\textwidth}Y@{}}
\toprule
\textbf{\textbf{Phase / request}} & \textbf{\textbf{Required condition}} & \textbf{\textbf{Successful effect}} & \textbf{\textbf{Failure or boundary}} \\
\midrule
Preserve completed parent & The source saves the agreement, assessment and settlement records before shutdown & The producer can assemble the package and sign the checkpoint after shutdown & The procedure cannot recover records that the source failed to save \\
Verify parent & Exact committed representation, historical assent, scientific replay and accepted source proof & Eligible verified-parent report & Missing/nonfinal source proof is pending; invalid/contradictory evidence is rejected \\
Stop at destination & Decision not to commission a child & No new child identity, consent obligation or reserves & Does not reverse parent payment or impose a global future-funding veto \\
Accept successor & Distinct child terms; approved import decision; fresh participant signatures; current authority; unused parent and nonce; local funds & Reserve new fee/bond, record child and consume parent digest atomically & Any failed guard rolls back reserves, participant nonces and import consumption \\
Settle successor & Authorized compliant assessment and accepted settlement conditions & Pay fixed beneficiary once; release bond under the accepted policy & Inconclusive science alone does not cancel compliant payment \\
Cancel/refund successor & Its own accepted cancellation/refund conditions & Affect only destination obligations and contributor entitlements & Imported-parent consumption remains; cancellation does not reopen that parent at this destination \\
Retry or use another destination & Retry reconciles local persisted state; another destination has its own state and new consent/funds & The same digest cannot be consumed twice locally; tested retries do not duplicate payment. A separately funded remote successor may be valid & No global one-child guarantee without additional coordination \\
\bottomrule
\end{tabularx}
\end{table*}

For a funder \texttt{j} in one programme, the ledger checks \texttt{D\_j = A\_j + R\_j + P\_j + T\_j}. Here \texttt{D\_j} is total deposits, \texttt{A\_j} is the unreserved balance, \texttt{R\_j} is the reserved fee share, \texttt{P\_j} is the cumulative fee paid for compliant work, and \texttt{T\_j} is the cumulative amount returned to the contributor. Acceptance moves a share from \texttt{A\_j} to \texttt{R\_j}; compliant settlement moves it from \texttt{R\_j} to \texttt{P\_j}. Cancellation releases \texttt{R\_j} to \texttt{A\_j} and leaves \texttt{T\_j} unchanged. An authorized refund moves \texttt{A\_j} to \texttt{T\_j}: the EVM transfers the funds to the original contributor, while the institutional ledger credits the contributor's separate recipient balance. On final-sanction settlement the reserved fee share moves from \texttt{R\_j} to \texttt{T\_j}. Compensation from forfeited executor collateral is recorded separately; it is not another return of the contributor's fee. None of these source accounts finances the successor.

Changing a parent participant, beneficiary, outcome or accepted procedure is not a successor update: it alters historical evidence and fails its original commitments. Changes to a new task belong in new signed terms. The implemented scientific lineage checker supports the pinned temporal follow-up; labels such as REPLICATE or REDIRECT do not by themselves establish support for arbitrary new scientific workflows.

A descriptive wrapper can attach unsigned annotations with a stated source. The annotations cannot change the roles, procedure, result, payment, source proof or rights. The two paths in Figure~2 come from a core inventory of 21 files. It contains the twelve parent files, five successor files, two trust files, the lineage record and its metadata. The wrapper's own metadata and annotations are outside that count.

To reproduce the inventory hash, split each validated relative path at the slashes and compare the components in order. If one sequence is a prefix of another, the shorter sequence comes first. In Python the rule is \texttt{sorted(paths, key=lambda p: tuple(p.split('/')))}. Thus \nolinkurl{parent/assessment.json} precedes \nolinkurl{parent-trust.json}. Each row retains its full path, byte count and SHA-256 digest. Only the order changes. We reproduced the 21-entry inventory hash with this rule. The rule applies only to the SFVP wrapper.

\subsection{Threat model and operational responsibility}

\begin{table*}[tp]
\centering\footnotesize
\caption*{Table S5 $\vert$ Adversaries, enforced checks and residual risk. Operational actions in the last column are requirements for a deployment decision or possible extensions, not additional evaluated mechanisms.}
\begin{tabularx}{\textwidth}{@{}P{0.2\textwidth}P{0.27\textwidth}P{0.25\textwidth}Y@{}}
\toprule
\textbf{\textbf{Actor / capability}} & \textbf{\textbf{Relevant enforced check}} & \textbf{\textbf{What remains possible}} & \textbf{\textbf{Operational responsibility}} \\
\midrule
Package sender changes committed bytes or claims another signer & File inventory, canonical representation, typed signatures and pinned identities & Denial of service within resource limits; untested attack classes & Preserve bounded parsing and source/version controls \\
Former controller reuses an old credential & Current epoch, action/domain, expiry and nonce for new operations & Historical signatures remain valid evidence of old assent & Do not treat present ownership as proof of past consent, or vice versa \\
Source operator signs false or incomplete history & Exact match to a separately accepted checkpoint & Dishonesty or a hidden fork behind that checkpoint & Select and authenticate a trusted checkpoint supplier; retain its policy and evidence \\
Approved importer falsely declares a parent eligible & Native importer signature plus fresh participant consent, commitments and reserves & Bogus-parent successor can pass when all other prerequisites are valid & Accountable importer and retained decision/verification record; quorum policy is an unevaluated extension \\
Two disconnected destinations fund the same parent & One consumed parent digest per destination & Two separately funded successors, potentially contrary to an exclusivity policy & Shared registry/coordination if exclusivity is required; faster checkpoint updates alone do not solve it \\
Response lost or process interrupted & Atomic institutional transitions, native state readback and retry guards & Incomplete adapter history or delayed progress despite correct balances & Preserve/reconstruct export evidence separately; the tested recovery is not an end-to-end re-handoff guarantee \\
\bottomrule
\end{tabularx}
\end{table*}

Minimum configuration requires externally authenticated source identities and exact checkpoint, permitted proof/profile and code, data/plan identities, expected source roles, a destination importer and policy, and current destination signing authority. The study freezes these inputs. It does not select a universally safe checkpoint-update interval, establish public-chain finality, or evaluate importer rotation and threshold-signing governance.

\subsection{Route configurations and matched comparisons}

\begin{table*}[tp]
\centering\footnotesize
\caption*{Table S6 $\vert$ Source recommendation and destination decision in each of the nine prespecified cases. The last column gives the first funder's share of the new fee. A dash means that the receiving parties did not fund a follow-up.}
\begin{tabularx}{\textwidth}{@{}lY P{0.20\textwidth}P{0.20\textwidth}r@{}}
\toprule
\textbf{Case} & \textbf{Route} & \textbf{Source recommendation} & \textbf{Destination decision} & \textbf{Share} \\
\midrule
01-ie & SQLite $\to$ EVM & Stop & Replicate & 3/5 \\
03-ei & EVM $\to$ SQLite & Stop & Replicate & 3/5 \\
05-ii & SQLite $\to$ SQLite & Stop & Replicate & 2/5 \\
\addlinespace[3pt]
07-stop-ie & SQLite $\to$ EVM & Stop & Stop & --- \\
09-stop-ei & EVM $\to$ SQLite & Stop & Stop & --- \\
08-stop-ii & SQLite $\to$ SQLite & Stop & Stop & --- \\
\addlinespace[3pt]
06-ie & SQLite $\to$ EVM & Replicate & Redirect & 2/5 \\
04-ei & EVM $\to$ SQLite & Replicate & Redirect & 2/5 \\
02-ii & SQLite $\to$ SQLite & Replicate & Redirect & 3/5 \\
\bottomrule
\end{tabularx}
\end{table*}

Replicate and Redirect are decision labels in the test records. Both branches applied the same 2007 model and 100~g threshold to the 2009 observations. The labels describe the funding decision and do not establish that the ledger can run a different workflow. Each funded destination used new participant identities and a new agreement. The second funder supplied the remainder of the fee. Only the six funded cases entered the cross-route comparisons in Table S7.

\begin{table*}[tp]
\centering\footnotesize
\caption*{Table S7 $\vert$ Reference route and two comparison routes for each combination of task and fee split. Route codes end in ie (institutional to EVM), ei (EVM to institutional), or ii (institutional to institutional). The share is the first funder's fraction. Each row compares the records on two routes with those on the reference route. The routes repeated the same prediction task.}
\begin{tabularx}{\textwidth}{@{}P{0.11\textwidth}P{0.12\textwidth}P{0.12\textwidth}P{0.17\textwidth}P{0.22\textwidth}Y@{}}
\toprule
\textbf{\textbf{Group}} & \textbf{\textbf{Side}} & \textbf{\textbf{Share}} & \textbf{\textbf{Anchor}} & \textbf{\textbf{Compared with anchor}} & \textbf{\textbf{Result}} \\
\midrule
G1 & Parent & 3/5 & 01-ie & 02-ii; 03-ei & Both equal \\
G2 & Parent & 2/5 & 04-ei & 05-ii; 06-ie & Both equal \\
G3 & Child & 3/5 & 01-ie & 02-ii; 03-ei & Both equal \\
G4 & Child & 2/5 & 04-ei & 05-ii; 06-ie & Both equal \\
\bottomrule
\end{tabularx}
\end{table*}

The retained normalization selects accepted epoch, spent amount, evidence and metadata hashes, compliance, sanction, outcome, status, settlement count, paid amount, assessment and audit-receipt hashes. It includes the accepted version, fee, bond, task budget, protocol and policy hashes, sanction mode, deadline and ordered fee shares; aggregate totals; scientific outcome; the economic record and audit policy; funder accounts in accepted order; executor bond; and current epoch. For payment recipients, the comparison asked whether the executor received the fee. Test account addresses could differ across services. Domain, programme/stage identifiers and actor addresses are not equated by this normalized comparison. We reconstructed the eight comparisons from the original records and obtained the same results.

\section{Test cases and recovery}

\subsection{Distinct evaluation sets}

Each of the nine handoffs contributed two historical exports to the comparison in Table S8. One described the original payment. The other recorded what the destination did next. Both verifiers classified all 18 as expected.

Nine \texttt{VERIFIED\_PARENT} decisions confirmed the earlier agreement. Six \texttt{VERIFIED\_LINEAGE} decisions also confirmed the link to a funded successor. Three \texttt{RECOMMENDATION\_ONLY} decisions described a stop at the destination. A source recommendation to stop could still appear in a verified lineage if the destination had funded a follow-up (Table S6).

We compared the six fields in Table S2 across verifiers and checked each against the original records. We checked the additional fields from verifier B separately. Both implementations shared libraries and project governance.

\begin{minipage}{\columnwidth}
\centering\footnotesize
\captionof*{table}{Table S8 $\vert$ Evaluation units and counts. We count sets separately because some share cases or checks.}
\renewcommand{\arraystretch}{1.09}
\begin{tabularx}{\columnwidth}{@{}P{0.29\columnwidth}YP{0.24\columnwidth}@{}}
\toprule
\textbf{Evaluation} & \textbf{Reported scope} & \textbf{Unit} \\
\midrule
Main handoff & Six continuations and three stops. Nine source agreements and six follow-ups. & Route and agreement \\
Producer comparison & Eight packages from two producers & Package entry \\
Historical exports & 9 verified parents, 6 verified lineages and 3 stop records & Export entry \\
Fixed semantic cases & Two verified, 25 rejected, one pending & Constructed case \\
Original adverse cases & 35 parent refusals, seven lineage refusals, three pending & Constructed case \\
EVM test suite & 30 named tests & Test with overlap \\
Institutional test suite & 29 tests & Test with overlap \\
Generated-input campaign & 2,200 scheduled. 2,097 applicable and 103 inapplicable. & Recipe/input pair \\
Native recovery & Five interruption points per ledger & Test case \\
Account dispatch & Direct and account-approved paths to SQLite & One paired comparison \\
Executor consent & Two accounts tested on each of two EVM ledgers & Four account and ledger pairs \\
\bottomrule
\end{tabularx}
\end{minipage}

\onecolumn
\subsection{Fixed semantic cases}
\begingroup\footnotesize\setlength{\tabcolsep}{5pt}\renewcommand{\arraystretch}{1.52}
\begin{longtable}{@{}P{0.23\textwidth}P{0.31\textwidth}P{0.09\textwidth}P{0.3\textwidth}@{}}
\caption*{Table S9 $\vert$ All 28 fixed semantic cases, transformations and observed checks. V = verified, R = rejected, P = pending. The decision shown is the expected decision and was observed by both A and B. H means that we changed a parent record and rebuilt its package. Where applicable, the test operator signed the revised institutional history. An early refusal leaves later signature checks untested. Other rows state their treatment directly. The original decisions come from the fixed-case run; first-check details come from its separately dated replay. The replay could not recover the original timing or source-line traces.} \\
\toprule
\textbf{\textbf{Case / intended rule}} & \textbf{\textbf{Transformation or treatment}} & \textbf{\textbf{A/B decision}} & \textbf{\textbf{First check A; first check B}} \\
\midrule
\endfirsthead
\multicolumn{4}{@{}l}{\small Table S9 $\vert$ Continued} \\
\toprule
\textbf{\textbf{Case / intended rule}} & \textbf{\textbf{Transformation or treatment}} & \textbf{\textbf{A/B decision}} & \textbf{\textbf{First check A; first check B}} \\
\midrule
\endhead
\midrule
\endfoot
\bottomrule
\endlastfoot
valid-\allowbreak{}control (P01--P14) & Unmodified parent from source worker 01-ie. & V / V & A: Successful parent completion. B: Successful parent completion. \\
valid-\allowbreak{}enrichment (P15) & Retained descriptive wrapper and separate pins. & V / V & A: Successful lineage completion. B: Successful lineage completion. \\
role-\allowbreak{}substitution (P05) & H: role substitution & R / R & A: Role signer differs. B: Signer does not hold required role. \\
stale-\allowbreak{}after-\allowbreak{}A-\allowbreak{}B-\allowbreak{}A (P06) & H: stale after A B A & R / R & A: Stale authority epoch. B: Epoch or deadline differs. \\
insufficient-\allowbreak{}source-\allowbreak{}reserve (P07) & H: insufficient source reserve & R / R & A: Fee reserve unavailable. B: Contributor reserve unavailable. \\
source-\allowbreak{}payee-\allowbreak{}substitution (P07) & H: source payee substitution & R / R & A: Stage projection differs. B: Replayed stages differ. \\
source-\allowbreak{}share-\allowbreak{}order-\allowbreak{}substitution (P05/P07) & H: source share order substitution & R / R & A: Stage projection differs. B: Replayed stages differ. \\
reused-\allowbreak{}action-\allowbreak{}nonce (P06) & H: reused action nonce & R / R & A: Action nonce already used. B: Action nonce repeated or changed. \\
substituted-\allowbreak{}workflow (P09) & H: substituted workflow & R / R & A: Workflow source identity differs. B: Pinned science inputs/workflow differ. \\
substituted-\allowbreak{}result (P09) & H: substituted result & R / R & A: Scientific evidence differs on replay. B: Full scientific evidence differs. \\
economic-\allowbreak{}check-\allowbreak{}substitution (P10) & H: economic check substitution & R / R & A: Rational is not reduced. B: Invalid reduced fraction. \\
audit-\allowbreak{}not-\allowbreak{}performed (P10) & H: audit not performed & R / R & A: Mandatory audit not completed. B: Audit commitment differs. \\
metadata-\allowbreak{}extra-\allowbreak{}profile (P14) & Append unsupported conformsTo profile; rehash and reseal with test operator. & R / R & A: Unsupported metadata profile. B: Profile list differs. \\
conflicting-\allowbreak{}checkpoint (P04) & Increment seal checkpoint sequence without re-signing. & R / R & A: External checkpoint conflicts. B: External checkpoint conflicts. \\
wrong-\allowbreak{}chain (P03) & Set parent sourceDomain.chainId to 31338 after sealing. & R / R & A: Source identity differs: sourceDomain. B: Source pin differs: sourceDomain. \\
wrong-\allowbreak{}code (P03) & Set parent codeHash to 32 bytes of 0x11 after sealing. & R / R & A: Source identity differs: codeHash. B: Source pin differs: codeHash. \\
unsupported-\allowbreak{}version (P03) & Set parent format to SFVP-Handoff/999 after sealing. & R / R & A: Parent format differs. B: Unknown parent version. \\
duplicate-\allowbreak{}JSON-\allowbreak{}property (P01) & Insert a second format property in parent.json after sealing. & R / R & A: Duplicate JSON key. B: Duplicate JSON property. \\
unsafe-\allowbreak{}member (P01) & Add package/extra-link as symlink to /etc/hosts; regular-file bytes, seals and external pin unchanged. & R / R & A: Package contains a link. B: Linked package member. \\
missing-\allowbreak{}root (P03) & Construct parent, then remove source-trust.json. & P / P & A: External trust missing. B: Required input missing. \\
missing-\allowbreak{}new-\allowbreak{}principal (P11) & Remove first successor envelope; rechain child history and refresh checkpoint signature and metadata. & R / R & A: Stage consent count differs. B: Ordered consent count differs. \\
insufficient-\allowbreak{}child-\allowbreak{}reserve (P07) & Reduce child deposit by one unit and re-sign that deposit with test funder; rechain child and refresh checkpoint/metadata. & R / R & A: Fee reserve unavailable. B: Contributor reserve unavailable. \\
repeated-\allowbreak{}parent-\allowbreak{}import (P06) & Insert second import of same parent with new stage ID, re-signed principals/importer; rechain child and refresh checkpoint/metadata. & R / R & A: Import parent already used. B: Destination import consumed. \\
STOP-\allowbreak{}false-\allowbreak{}entitlement (P13) & Copy STOP lineage, set childTermsHash to 32 bytes of 0x11 and rehash metadata. & R / R & A: STOP claims child identity. B: STOP creates child or funding. \\
protected-\allowbreak{}field-\allowbreak{}enrichment (P15) & Copy wrapper and separate pins; set first unsigned annotation to fee=1. & R / R & A: Protected sidecar field. B: Protected or repeated annotation. \\
unsealed-\allowbreak{}byte-\allowbreak{}change (P02) & Append newline to committed data.csv after sealing. & R / R & A: Parent file map differs. B: Parent file map differs. \\
native-\allowbreak{}call-\allowbreak{}substitution (P08) & H: native call substitution & R / R & A: Native calldata differs. B: Native call bytes differ. \\
parent-\allowbreak{}projection-\allowbreak{}substitution (P12) & Increment parent paid projection by one; rehash and reseal with test operator. & R / R & A: Parent summary differs: paid. B: Parent projection differs: paid. \\
\end{longtable}
\endgroup
\twocolumn

The share-order case reaches projection comparison, while the economic-substitution case reaches reduced-fraction validation. Neither is credited as isolated execution of every deeper rule suggested by its name. Fixed semantic fixtures may deliberately re-sign test-operator history or particular test actions to reach such checks. This differs from the generated-input campaign, which does not replace original participant signatures or external trust pins.

The unsafe-member case added a symbolic link named \nolinkurl{package/extra-link} that pointed to \texttt{/etc/hosts}. Both verifiers refused the link under P01. A list of regular files and their hashes would miss this change. We retained the recipe and diagnostics that identify the link, but no snapshot of the original directory. Reconstructing the test required only the link and its path.

For each case, we recorded the original decision, the changes to the input and the treatment of signatures and trust references. A later replay identified the first check that rejected each invalid case. We retained both versions of verifier B for the filename-order comparison in Figure~2.

\subsection{Native recovery boundaries}

\begin{table*}[tp]
\centering\footnotesize
\caption*{Table S10 $\vert$ Five points at which we interrupted each service. In each of the ten cases, we checked the effect on payments. We did not export the recovered history and import it into another service.}
\begin{tabularx}{\textwidth}{@{}P{0.2\textwidth}P{0.25\textwidth}P{0.28\textwidth}Y@{}}
\toprule
\textbf{\textbf{Boundary}} & \textbf{\textbf{SQLite procedure}} & \textbf{\textbf{Local Anvil procedure}} & \textbf{\textbf{Main invariant}} \\
\midrule
Before acceptance commitment & Terminate around the precommit hook and reopen the database & Keep a submitted transaction pending before mining & No committed reservation is invented. \\
Acceptance committed, response lost & Reopen after committed state with no caller acknowledgement & Read the included transaction and resulting state & Retry does not duplicate acceptance or reserves. \\
Before settlement commitment & Interrupt before the payment transaction commits & Keep settlement pending before inclusion & No completed payment is inferred prematurely. \\
Payment completed, acknowledgement lost & Read back committed payment and retry & Reconcile inclusion and retry & Payment is not duplicated. \\
Restart and readback & Reopen persisted state & Controlled stop, exact state-file reload and readback & Parent, child and per-party accounting agree. \\
\bottomrule
\end{tabularx}
\end{table*}

Every fixture preserves an already settled local parent, adds 150 new synthetic child units and obtains fresh consent and importer attestation. The 150 units funded the recovery tests. Across all ten cases, each party's balance reconciled and no payment was duplicated. EVM restart is controlled state restoration, not power-loss, reorganization or public-consensus testing.

When the adapter lost an acknowledgement, an event could be missing from its memory even though the ledger had recorded the payment. Receipts and balances showed which payments had occurred. Recovering a complete sequence of events would require further evidence.

\subsection{Generated-input campaign}

The source, rules, input inventories, trust pins, operators, schedule, expected outcomes and limits were frozen before execution. The seed namespace is \nolinkurl{R8-MR02-2026-11-01-v1}; the frozen-manifest SHA-256 is \nolinkurl{b602ef0d1c92787ee952726658cce6e17a5639fc068d0799819424497719fd6e}. The schedule cycles through 27 input entries, not 27 independent scientific datasets or 27 distinct schema types.

\begin{table*}[tp]
\centering\footnotesize
\caption*{Table S11 $\vert$ Results for the 2,200 scheduled changes to the test inputs. The total includes changes that could not be applied to the assigned input. The counts describe this schedule and do not estimate how often particular failures occur in use.}
\begin{tabularx}{\textwidth}{@{}P{0.28\textwidth}P{0.12\textwidth}P{0.17\textwidth}P{0.18\textwidth}Y@{}}
\toprule
\textbf{\textbf{Family}} & \textbf{\textbf{Scheduled}} & \textbf{\textbf{Invalid and rejected by both}} & \textbf{\textbf{Valid and accepted by both}} & \textbf{\textbf{Inapplicable}} \\
\midrule
Payload corruption & 1,000 & 1,000 & 0 & 0 \\
Structure-aware mutation & 1,000 & 897 & 0 & 103 \\
Byte-preserving transport & 200 & 0 & 200 & 0 \\
\textbf{Total} & \textbf{2,200} & \textbf{1,897} & \textbf{200} & \textbf{103} \\
\bottomrule
\end{tabularx}
\end{table*}

Payload operators flip bits, truncate or insert bytes in committed files. Structure-aware operators target fields, types/bounds, roles, domains, epochs, amounts/shares, predecessors, protected annotations, duplicate keys, versions, paths and signatures. Original principals are not re-signed and external pins/checkpoints are not replaced. Valid controls change only ZIP order or compression and preserve every extracted byte. Rule-based expectations are fixed independently of observed verifier agreement.

All applicable cases produced the expected decisions. Neither verifier crashed, exceeded the time limit or returned unexpected values in the fields we checked. File integrity and parsing checks detected most invalid inputs before later rules could run. Table S9 identifies fixed cases that reached those later checks. We checked the recorded log in three parts and as a whole. Repeating the schedule from a fresh copy reproduced the same outcomes for all 2,200 entries.

\section{Exact replay of the scientific and financial fixtures}

\subsection{Scientific purpose, input and fit}

Both services used the same \href{https://github.com/allisonhorst/palmerpenguins/blob/8957207b78d6ccd1b4654a9dd9c9041b657478ab/inst/extdata/penguins.csv}{version of the palmerpenguins data} \citep{palmerPenguins}. The SHA-256 digest of the 15,241-byte CSV file is \nolinkurl{f204db2c753b0937caac3cb35258562c14f073e4bbc76be24b4c51ce22767a93}. Of its 344 rows, 151 Ad\'{e}lie records had the flipper length, body mass and year required for analysis. One further Ad\'{e}lie record lacked a required measurement. The eligible rows split into 49 training records from 2007, 50 parent-evaluation records from 2008 and 52 successor-evaluation records from 2009. We applied no filter for island or sex.

For each training bird, let $x_i$ be flipper length in millimetres and $y_i$ body mass in grams. With training means $\bar{x}$ and $\bar{y}$, the fitted slope $b$ and intercept $a$ are

\begin{equation*}
\begin{gathered} b=\frac{\sum_i (x_i-\bar{x})(y_i-\bar{y})}{\sum_i (x_i-\bar{x})^2},\\ a=\bar{y}-b\bar{x}. \end{gathered}\tag{S.1}
\end{equation*}

The denominator must be nonzero. The exact reconstructed values are \texttt{b = 1528275/49094} g/mm and \texttt{a = -103691175/49094} g. Both evaluation years use this unchanged fit. The comparator predicts the 2007 mean mass.

For each bird in 2008 or 2009, we calculated the distance in grams between its measured mass and each prediction. Equation (S.2) gives the two distances. Equation (S.3) gives the reduction in error after subtracting the agreed 100~g threshold.

\begin{equation*}
\begin{gathered} e_i^{\mathrm{base}}=\operatorname{abs}(y_i-\bar{y}_{2007}),\\ e_i^{\mathrm{model}}=\operatorname{abs}(y_i-(a+b x_i)). \end{gathered}\tag{S.2}
\end{equation*}

\begin{equation*}
d_i=e_i^{\mathrm{base}}-e_i^{\mathrm{model}}-100\,\mathrm{g}.\tag{S.3}
\end{equation*}

Absolute value counts a prediction 50~g below the measured mass as the same size of error as one 50~g above it.

For each bird, $d_i$ is positive if the model reduces the absolute prediction error by more than 100~g. The parties chose this threshold for the agreement. An exact tie ($d_i=0$) does not enter the sign test. Under the null hypothesis, either sign has probability $1/2$ among nontied observations. We treated the signs as independent within each evaluation year. For $w$ positive differences among $n$ nontied observations, the lower and upper tail probabilities are

\begin{equation*}
\begin{gathered} L=\frac{\sum_{j=0}^{w}\binom{n}{j}}{2^n},\qquad U=\frac{\sum_{j=w}^{n}\binom{n}{j}}{2^n}. \end{gathered}\tag{S.4}
\end{equation*}

We assigned \texttt{supported} when $U\leq 1/40$ and \texttt{not\_supported} when $L\leq 1/40$. The latter requires evidence that the median reduction in error falls below 100~g. If neither condition held, the result was \texttt{inconclusive}. With no nontied rows, both tails equal one and the result is inconclusive. We used exact rational arithmetic.

\subsection{Scientific outputs and interval}

\begin{table*}[tp]
\centering\footnotesize
\caption*{Table S12 $\vert$ Prediction errors and sign-test results for the 2008 and 2009 evaluations. The interval shows how far the median reduction in error could lie above or below the 100~g threshold. On this scale, zero represents a reduction of exactly 100~g. No observation fell exactly at the criterion.}
\begin{tabularx}{\textwidth}{@{}P{0.39\textwidth}P{0.28\textwidth}Y@{}}
\toprule
\textbf{\textbf{Quantity}} & \textbf{\textbf{Parent evaluation: 2008}} & \textbf{\textbf{Successor evaluation: 2009}} \\
\midrule
Eligible evaluation rows & 50 & 52 \\
Model mean absolute error, g & 315.212 & 383.422 \\
Baseline mean absolute error, g & 366.429 & 391.690 \\
Mean error improvement (difference before display rounding), g & 51.217 & 8.267 \\
Reductions in absolute error above / below 100~g & 18 / 32 & 19 / 33 \\
Lower-tail probability & 0.032454323536 & 0.035197110534 \\
Upper-tail probability & 0.983580431218 & 0.981758299996 \\
Interval order positions, one-based & 18 and 33 & 19 and 34 \\
Median threshold-adjusted interval, g & \ensuremath{-}118.424 to 1.048 & \ensuremath{-}192.340 to 6.095 \\
Output & Inconclusive & Inconclusive \\
\bottomrule
\end{tabularx}
\end{table*}

Sort all \texttt{M} differences, including ties, and choose the largest admissible \texttt{k} satisfying

\begin{equation*}
\frac{\sum_{j=0}^{k-1}\binom{M}{j}}{2^M}\leq\frac{1}{40}.\tag{S.5}
\end{equation*}

The interval is closed, with endpoints \texttt{d\_(k)} and \texttt{d\_(M-k+1)}. Its exact endpoints are \texttt{[-40697225/343658, 360225/343658]} g for 2008 and \texttt{[-33049675/171829, 2094475/343658]} g for 2009. If no admissible index exists, the interval is unbounded.

The nominal 95\% interval for the median assumes that the paired differences $d_i$ within each year are independent and come from the same continuous distribution. Ties can make the interval conservative. The field study sampled paired adults at marked nests \citep{palmerStudy}. The data file does not identify all shared nests or repeated observations of an animal. Such dependence could affect both the sign test and the interval's coverage. We interpret the two labels as classifications of these records under the agreed rule. We fixed the plan before analysing the CSV file, although illustrative metadata were already visible.

\subsection{How the agreed fee was checked}

Let $H$ denote honest execution and $D$ the specified deviation. The deviation saves the executor $\delta$ in costs or gives the executor an equivalent benefit. The fee $F$, bond $S$, execution cost $C$, benefit $\delta$, utilities $U_H$ and $U_D$, and continuation values $V_H$ and $V_D$ use the same monetary unit.

The probability of an audit is $q$. Conditional on an audit, the probability of effective enforcement is $\gamma$. Their product $v=\gamma q$ gives the probability of both events. Given both, the probability of a sanction is $\alpha$ under $H$ and $\beta$ under $D$. A sanction costs the executor the fee and bond. The financing cost of the bond is $\rho S$. Equations (S.6) and (S.7) give the expected utility of honest execution and its advantage over the deviation under these assumptions.

\begin{equation*}
U_H=(1-v\alpha)F-(v\alpha+\rho)S-C+V_H.\tag{S.6}
\end{equation*}

\begin{equation*}
\begin{aligned} U_H-U_D={}&v(\beta-\alpha)(F+S)\\ &-\delta+V_H-V_D. \end{aligned}\tag{S.7}
\end{equation*}

We set $C=1$, $\delta=3/5$, $\alpha=1/20$, $\beta=4/5$, $\gamma=q=1$, $\rho=1/20$, $S=V_H=V_D=0$ and both utility margins to $1/1000$. The liquidity constraint $0\leq S\leq 1$ applies only to the bond. The fee has a separate cap of five model units. With no bond, participation requires $F\geq1001/950$ and the incentive condition requires $F\geq601/750$. One model unit equals one million local units. Rounding the larger bound up to the nearest local unit gives a fee of 1,053,685.

At that fee, $U_H=1{,}000.75$ and $U_H-U_D=190{,}263.75$ in local units. A fee one unit lower gives $U_H=999.8$, below the required margin of 1,000. The funders' shares of 632,211 and 421,474 sum to the fee. The calculation checks the rounding rule under assumed costs and probabilities. It gives no estimate of the actual cost of this work.

\subsection{Plain-text equations}

The submission includes the following equations as plain text in \nolinkurl{anc/equations_plain_text.txt}.

\begin{Verbatim}[fontsize=\footnotesize,breaklines=true,breakanywhere=true]
S.1 b = sum_i((x_i - xbar)*(y_i - ybar)) / sum_i((x_i - xbar)**2)
    a = ybar - b*xbar
S.2 e_base_i = abs(y_i - ybar_2007)
    e_model_i = abs(y_i - (a + b*x_i))
S.3 d_i = e_base_i - e_model_i - 100 g
S.4 L = sum_{j=0..w}(choose(n,j)) / 2**n
    U = sum_{j=w..n}(choose(n,j)) / 2**n
S.5 sum_{j=0..k-1}(choose(M,j)) / 2**M <= 1/40
    Choose the largest admissible k; closed interval [d_(k), d_(M-k+1)].
S.6 U_H = (1 - v*alpha)*F - (v*alpha + rho)*S - C + V_H
S.7 U_H - U_D = v*(beta-alpha)*(F+S) - delta + V_H - V_D
    v = gamma*q. Monetary quantities are model units unless multiplied by 1,000,000.
\end{Verbatim}

\section{Execution environment and reproducibility}

\subsection{Computational inputs}

The main handoff tests used signed test agreements, synthetic trust files and the public measurements in S3. Table S14 identifies the study records we used for the checks in S4.2. The public integration release covers the separate account experiments in S4.5 and S4.6.

\subsection{Execution modes}

Using the saved files, we checked the signatures and recalculated the reported values, including the prediction errors and payments. A separate replay generated the same 2,200 cases from the fixed inputs and seeds. Both modes ran without starting the original source service, database or EVM node.

\begin{table*}[tp]
\centering\footnotesize
\caption*{Table S13 $\vert$ Local checks on macOS 27.0.1 ARM64 with Python 3.14.7, Solc 0.8.30, Forge 1.8.6 and Anvil 1.8.6. We ran these checks within the project.}
\begin{tabularx}{\textwidth}{@{}P{0.23\textwidth}P{0.4\textwidth}Y@{}}
\toprule
\textbf{\textbf{Mode}} & \textbf{\textbf{Recorded scope and result}} & \textbf{\textbf{What is not regenerated}} \\
\midrule
Retained-study checking & Fresh current copy without Git history; signed controls, 28 fixed cases, exact calculations and reporting/integrity checks pass & Original source-shutdown transactions and interruption experiment \\
Frozen generated replay & The same 2,200 recipes: 1,897 invalid refused, 200 valid accepted, 103 inapplicable; no discarded rows & A new independent sample or a real-world attack distribution \\
Python units & 112 passed, none failed or skipped; generated outputs isolated and source inventory unchanged & A new scientific study \\
Contract rebuild and Solidity units & Creation/runtime code and metadata match; all 27 ABI entries match with ordered arguments exact; 14 unit tests pass, with 32 rounding fuzz trials at seed 0x01 & Public-chain deployment, finality, or full native handoff reproduction \\
Client/EVM units & 31 passed, none skipped; one loopback node stopped and reaped & The nine source-shutdown cases (six continuations and three stops) or ten recovery fixtures \\
Native handoff and recovery & We checked the saved execution traces and payment receipts & We did not repeat the original shutdown or interruption experiments \\
\bottomrule
\end{tabularx}
\end{table*}

Both original ledger suites in Table S8 tested all three outcome labels with a fee of 100 units and a bond of 50. For each compliant outcome the executor received the fee and recovered the bond once. A second settlement failed. In a separate final-sanction case, the funders recovered their respective fee shares of 60 and 41 units. They also received 4 and 3 units, respectively, from the forfeited bond of 7. These tests used individual agreements. The end-to-end handoffs used no bond.

The later client/EVM suite added a test for distinct deployment domains to the 30 original methods in Table S8. We counted the replay of the same 2,200 cases once. The source and study inventories stayed unchanged.

The Linux runs in S4.5 and S4.6 tested the two account integrations.

\subsection{Node identity and historical environment}

The original node-binary SHA-256 is \nolinkurl{04edadf755498160912c6ee799ada3ccef3af338a201b1d03b424a5d45969f45}. The matching retained binary reports Anvil 1.8.6, commit \nolinkurl{6bad0a66de7c83f7b33695044138f0f5fa4c5990}, build \nolinkurl{2026-10-21T17:44:12.747118000Z}. We obtained the version from the matching binary after the original run.

The original Anvil configuration used 127.0.0.1, an ephemeral port, chain ID 31337, one thread and silent output. It started without a saved state. Some launch commands survive only in part. The recovery tests used the \nolinkurl{--state} option. Their records confirm that both nodes exited and give the hashes of the saved states. The original build used Solidity 0.8.30+commit.73712a01 with viaIR, 200 optimizer runs and the Cancun target. The original records identify Python 3.14.7 but omit the operating system and CPU. The macOS ARM64 configuration in Table S13 describes the later checks.

\subsection{Result and source map}

\begin{table*}[tp]
\centering\footnotesize
\caption*{Table S14 $\vert$ Records the authors used to check the main handoff study. Sections S4.5 and S4.6 identify the records available in the public integration release.}
\begin{tabularx}{\textwidth}{@{}P{0.31\textwidth}Y@{}}
\toprule
\textbf{\textbf{Evidence}} & \textbf{\textbf{Retained record}} \\
\midrule
Exact predicate calls and dynamic arguments & \nolinkurl{predicate_conditions.csv} and \nolinkurl{predicate_source_lock.json} in the retained study \\
Case transformation and first-check index & \nolinkurl{fixed_cases.csv} and per-case descriptors/diagnostics \\
Comparison groups and anchors & \nolinkurl{matched_groups.csv}, \nolinkurl{matched_pairs.csv}, \nolinkurl{matched_evidence.json} \\
Six returned parent bindings & \nolinkurl{a_bindings.csv} and \nolinkurl{a_binding_expected_values.json} \\
Message schemas and behavior sources & \nolinkurl{schema_checks.json} and \nolinkurl{behavior_source_checks.csv} \\
Original adverse/backend cohorts & \nolinkurl{original_45_cases.json}, \nolinkurl{original_backend_tests.csv}, \nolinkurl{original_institutional_tests.csv} \\
Original gas and signatures & gas\_receipts.csv, gas\_by\_operation.csv, gas\_reconciliation.json, acceptance\_signature\_roles.csv \\
Original node identity & \nolinkurl{runtime_identity.json} (see S4.3) \\
Current qualification and campaign receipts & Run and replay receipts for the tests in Table S13. Sections S4.5 and S4.6 identify the separate account experiments. \\
\bottomrule
\end{tabularx}
\end{table*}

Table S9 pairs the original decisions with the first checks observed during replay. Table S2 lists the six fields we compared between the verifiers.

For Table~5, we identified each receipt by run, route, node session, chain and transaction hash. Separate local nodes can produce the same transaction hash. We classified reverts first. The 12 categories cover all 90 original transactions and total 45,792,509 gas.

The wrapper passed 63 mandatory checks and skipped three. It passed 163 recommended checks, failed three and skipped six. The wrapper named no publisher and specified no licence terms. We checked Workflow Run 0.6 separately from the external validator's older profile.

\subsection{Evidence for the project account integration}

The separate integration ran on Linux AArch64 with Python 3.14.4, Forge 1.8.6 and Solc 0.8.33. The Lab source commit was \nolinkurl{d399cdea66b6e91fb0fa2dd15e99abb8293da9b9}. The institutional SFVP source came from commit \nolinkurl{fd64b2f07262f0d59d85d37af8df9cfe4a466e3b} and used its verified runtime files. The direct and Lab-approved paths share the same synthetic input and are one controlled comparison.

The initial launch stopped because the runner formatted a file digest without its required prefix. No Lab code had run at that point. Before resuming, we verified the saved receipts for the source and the direct successor. Each of those stages executed once. The public integration release includes the runner, recorded decisions, settlement checks and initial failure.

The \href{https://github.com/VibeCodingScientist/sfvp-OCL-integration/blob/d074e9d373ce5385cd00be91c884d4732b8f019f/evidence/result.json}{versioned dispatch record} gives the settlement counts and the outcomes of the decision checks. A new dispatch run requires access to both source revisions listed above. To check the saved receipts offline, run the following command at the root of the integration release.

\noindent\mbox{\small\texttt{python3 -I -B scripts/verify\_dossier.py}}

\subsection{Transferable executor accounts}

\textbf{Design.} The \href{https://github.com/VibeCodingScientist/sfvp-OCL-integration/blob/d074e9d373ce5385cd00be91c884d4732b8f019f/README.md}{integration release} credits the proposal to use the Lab account as a signing executor and fee recipient and to test the return of a former owner. The programme epoch identifies the period of programme authority. The terms version identifies which terms the parties signed. The executor authority version changes when control of the executor account changes hands.

\textbf{Method.} Each source paid its executor at authority version 1. After the source stopped, a trusted observer supplied the export digest. Each destination recreated its account configuration and matched the executor address to the export. We derived the SFVP contract from the ledger in S4.5. It checked the executor version before asking the account to validate the signature. The control account incremented its own counter. A test copy of the LabNFT incremented its counter on transfer. The two implementations had different addresses.

\textbf{Observations.} Control passed from A (version 1) to B (2), back to A (3), and finally to B (4). Both ledgers rejected the version-1 approval at versions 2 and 3. At version 4, both refused the follow-up until B gave fresh consent. On the SFVP derivative, each refusal left the stage absent, the parent and import nonce unused, zero reserved and 100 units available. After fresh consent, each destination paid its executor 100 units once. Both ledgers refused a second settlement and relied on the observer's digest. Only the SFVP derivative required a test importer, signed submission and signed assessment. We did not authenticate the historical block independently or run the two base-profile verifiers on these exports.

\begin{minipage}{\linewidth}
\textbf{Reproduction.} The \href{https://github.com/VibeCodingScientist/sfvp-OCL-integration/tree/d074e9d373ce5385cd00be91c884d4732b8f019f/transferable-executor-v1}{experiment and receipts} identify the sources, tools and checks. A repeat run on the same Linux AArch64 host used a fresh source archive, staged dependencies and one worker. Eight phases passed. The four exports, four checkpoint files and four destination receipts matched byte for byte. An earlier run also selected an inherited test suite. The corrected runner requires one test per phase.

The simplified ledger and reference account can run with the released code and the specified tools. The other cases require the SFVP source, the Onchain Labs source or both. To verify all four pairs of receipts offline, run the following command in the \nolinkurl{transferable-executor-v1} directory.

\noindent\mbox{\small\texttt{python3 -I -B scripts/verify\_dossier.py}}
\end{minipage}

\end{document}